%% file: main.tex
\documentclass[12pt]{article}
\usepackage[margin=1in]{geometry}
\usepackage{amsmath,amssymb,amsthm,mathtools}
\usepackage{enumitem}
\usepackage{booktabs}
\usepackage{array}
\usepackage[colorlinks=true,linkcolor=blue,citecolor=blue,urlcolor=blue]{hyperref}
\usepackage{xcolor}
\usepackage{tikz}
\usepackage{algorithm}
\usepackage{algpseudocode}
\usepackage[font=small,labelfont=bf,labelsep=period,margin=2em]{caption}
\usepackage{flafter}
\input{sections/macros}

\ifdefined\readercopy
  \usepackage[switch,mathlines]{lineno}
  \usepackage{fancyhdr}
  \AtBeginDocument{\linenumbers}
  \ifdefined\printcopy \fi
\fi

\title{Polynomially Many Queries Suffice for Black-Box Nested Fixpoint Evaluation}
\author{Somesh Jha\\ University of Wisconsin--Madison
  \and Prasad Chalasani\\ Langroid}
\date{\textit{To the memory of Helmut Veith (1971--2016)}}

\begin{document}
\maketitle

\begin{abstract}
\input{sections/abstract}
\end{abstract}

\input{sections/intro}
\input{sections/prelims}
\input{sections/poly}
\input{sections/instances}
\input{sections/theorem}
\input{sections/lean}
\input{sections/lazy}
\input{sections/sharing}
\input{sections/experiments}
\input{sections/related}
\input{sections/discussion}
\input{sections/ack}
\input{sections/aiuse}

\bibliographystyle{plain}
\bibliography{refs}

\end{document}

%% file: sections/macros.tex
\newtheorem{theorem}{Theorem}
\newtheorem{lemma}[theorem]{Lemma}
\newtheorem{proposition}[theorem]{Proposition}
\newtheorem{corollary}[theorem]{Corollary}
\theoremstyle{definition}

\newcommand{\B}{\mathbb{B}}

\newcommand{\Bd}{\mathrm{Bd}}
\newcommand{\flo}{\operatorname{flo}}
\newcommand{\cei}{\operatorname{cei}}
\newcommand{\Emu}{E_{\mu}}
\newcommand{\Enu}{E_{\nu}}
\newcommand{\FT}{F_T}
\newcommand{\FTd}{\widetilde{F}_T}
\newcommand{\BCJLM}{\textsf{BCJLM}}

%% file: sections/abstract.tex
An algorithm that reads the whole graph of an explicit parity game can solve it in time
polynomial in the graph size, hence in the number $n$ of states after priority compression.
To model symbolic access to the same $n$ states, we count calls to a one-step function
that a model checker can query on sets of states.
Computing a nested fixpoint of this monotone function underlies both parity games and
modal $\mu$-calculus model checking. We show that polynomially many calls (queries)
suffice. For every monotone one-step function on $n$ states with $d$ nested fixpoints,
an algorithm computes the nested fixpoint with $O(n^2\log(nd+2))$ queries, and the
theorem is machine-checked in Lean~4. For comparison, Parys states a lower bound of
$\Omega(n^2/\lg n)$ queries when the fixpoints alternate. Only queries are counted: our
algorithm's work between queries is exponential in $n$. If a recent unrefereed result on
contraction maps holds, a different algorithm makes a number of queries polynomial in $n$
and $d$ and also does a number of bit operations polynomial in $n$ and $d$ between them. For parity games with known priorities, $2n+2$
queries determine the one-step function. So ``polynomial'' can mean time on the explicit
graph, for which a Lean proof has recently been reported; the number of queries, which we settle; or both queries and the
work between them, which we settle under that assumption. A symbolic version, which
also limits the sets and the control memory used between queries, remains open.

Arnold, Niwi\'nski and Parys (ANP, CSL 2021) constructed expressions that force their
prescribed tree-driven evaluators to use universal trees and hence, in the worst case,
quasi-polynomially many queries. Our second result concerns a natural algorithm whose work
between queries is small. It is a variant of the tabled algorithm of Browne, Clarke, Jha, Long and Marrero
(1997) with ANP's warm start: it stops each iteration once its value is stable and reuses
stored results. For every equitable tree $T$ of height $h\ge1$ with $n\ge2$ leaves, we prove
that it evaluates ANP's dual expression $\FTd$ of alternation depth $d=2h$ with at most
$h(h+1)n-h^2$ queries. Equality holds exactly when $T$ is a broom. The value, the query
bound and the equality case are machine-checked in Lean~4. In experiments on sixteen
benchmark families of parity games, query counts for tabled evaluation rose rapidly on
several counter families. We also construct a 15-vertex game on which a proposed
table-sharing heuristic returns an incorrect winning region.

%% file: sections/intro.tex
\section{Introduction}\label{sec:intro}

Explicit parity games are reported to be in P: Fijalkow describes a machine-checked proof in
Lean~\cite{Fijalkow26}, building on OpenAI's Lean development of strongly polynomial
linear programming~\cite{OpenAI26LP}. Neither has yet been refereed, and we have not
checked them ourselves.
An algorithm that reads the whole game graph can solve the game in time polynomial in
the size of that graph. The priorities can be renumbered to values at most $O(n)$,
keeping their relative order and parity (consecutive occupied priorities of equal parity
may be merged), and then this size is polynomial in the number $n$ of
vertices. Symbolic model checking motivates a different measure
on the same $n$ states. We count calls, or \emph{queries}, to the one-step function on
sets of states. The algorithm accesses the function only through these queries, which
model the predecessor computations of a symbolic model checker.

\paragraph{Three meanings of ``polynomial''.}
The word ``polynomial'' has three different meanings here, and they are easy to confuse.
All three are measured in the number $n$ of states and, for general expressions, also
in the number $d$ of nested fixpoints. For parity games the priorities can be compressed
so that $d=O(n)$, and then a polynomial in $n$ and $d$ is a polynomial in $n$.
\begin{enumerate}
\item \emph{Time on the explicit graph.} The algorithm is given the game graph as input
  and runs in time polynomial in the length of that input. This is the sense in which
  explicit parity games are reported to be in P~\cite{OpenAI26LP,Fijalkow26}.
\item \emph{Queries.} The algorithm never sees the graph. It learns about the one-step
  function only by querying it on sets of states, and only the queries are counted; all
  other work is free. This is the question asked by Parys~\cite{Parys13} and by Arnold,
  Niwi\'nski and Parys~\cite[Problem~1.1]{ANP21} (ANP): do polynomially many queries
  suffice to compute the nested fixpoint, for every monotone one-step function? We prove
  that they do. (Parys attributes the model to Long et al.~\cite{LBCJM94}, and ANP credit
  the measure to Browne, Clarke, Jha, Long and Marrero~\cite{BCJLM97}.)
\item \emph{Queries and work.} The algorithm makes polynomially many queries and also
  does polynomially many bit operations between them. We achieve this only under an
  assumption, a recent unrefereed theorem on contraction maps, and with a different
  algorithm from the one for the second meaning (Section~\ref{sec:polytime}). One may
  also ask for a symbolic algorithm, which works only with whole sets of states between
  queries, as a symbolic model checker does. Stated naively this is no restriction,
  because whole sets can encode bits (as the empty set and the set of all states), so
  set operations can simulate ordinary computation. A precise version must also charge
  the memory of the algorithm that controls the set operations;
  Section~\ref{sec:discussion} states one, which remains open.
\end{enumerate}
An example shows why the first meaning does not answer the other two. A system with
$100$ Boolean variables can have $n=2^{100}$ states, even when a few kilobytes describe
its transitions. A symbolic model checker works with that description and never lists
the states. Applying an explicit solver as given would first require building a graph
with $2^{100}$ vertices. In the query model the algorithm knows the $n$ states and the
order of the fixpoints, and only the one-step function $f$ is hidden. In one query it
chooses one set of states per fixpoint variable and gets back a single set. An explicit
solver reads individual edges; to use it here one would first have to obtain that
information from queries, and for a general monotone $f$ there need not be a game graph
at all. So ``parity games are in P'' does not answer the query question. Bounds in the
query model are measured in $n$ too, so even $n^2$ queries means $2^{200}$ queries in
this example; they give no guarantee of polynomial cost in the length of the
description. What they measure is how the number of queries grows with $n$:
polynomially, like $n^2$, or faster, like $n^{\lg n}$, or like $n^d$, whose exponent
grows with the number of fixpoints.

\paragraph{Our results.}
Our main result, Theorem~\ref{thm:poly}, settles the second question. For every
monotone one-step function on $n$ states with $d$ nested fixpoints, an algorithm computes
the nested fixpoint with $O(n^2\log(nd+2))$ queries. Parys states that
$\Omega(n^2/\lg n)$ queries can be necessary when the fixpoints alternate~\cite{Parys13};
if so, the bound is within logarithmic factors of optimal. The algorithm does
exponential work between queries, which the model allows. Section~\ref{sec:polytime}
shows that, if a recent unrefereed result on contraction maps~\cite{Fearnley26} holds,
a different algorithm makes polynomially many queries and also does polynomial work
between them.

Our second result concerns a natural algorithm whose work between queries is small. ANP
constructed nested-fixpoint expressions to prove a quasi-polynomial lower bound for their
tree-driven evaluators. We show that an adaptive tabled algorithm from 1997, combined
with ANP's warm start, evaluates the duals of these expressions with polynomially many
queries, doing only $O(d)$ set operations between queries.

\subsection{Motivation}

\paragraph{Nested fixpoints in verification.}
Many questions in verification ask whether a system can be kept within some behaviour
forever: whether a server answers every request eventually, whether a controller can keep a
plant safe against any environment, whether a protocol can always return to a good state.
The modal $\mu$-calculus~\cite{Kozen83} is a logic for such properties. Its formulas are
built from propositions about states, Boolean connectives, a ``next step'' modality and two
fixpoint operators: a least fixpoint $\mu$, which expresses that something happens after
finitely many steps, and a greatest fixpoint $\nu$, which expresses that something can go on
forever. The meaning of a formula on a model is a set of states, and fixpoint operators
nest: properties such as ``infinitely often'' need a $\mu$ inside a $\nu$. Checking a
formula therefore means computing a \emph{nested fixpoint}, in which $\mu$'s and $\nu$'s
typically alternate. The number of alternations, the \emph{alternation depth}, is what makes this
hard. We write $d$ for the number of nested fixpoints; it equals the alternation depth
when $\mu$ and $\nu$ alternate.

In practice, models are far too large to list state by state. Symbolic model
checkers~\cite{Burch92} represent sets of states by formulas, most often by \emph{binary
decision diagrams} (BDDs~\cite{Bryant86}), a compact graph representation of Boolean
functions, or by SAT formulas. They compute a fixpoint by repeatedly applying a set
transformer, such as ``the states with some successor in $S$'', to the current set until it
stops changing. Each application can involve expensive operations on large BDDs.
Counting applications captures this part of the cost.

\begin{figure}[t]
  \centering
  \begin{tikzpicture}[>=stealth, every node/.style={font=\small},
      ev/.style={circle,draw,minimum size=8mm}, od/.style={rectangle,draw,minimum size=7mm}]
    \node[ev] (a) at (0,0) {$a{:}2$};
    \node[od] (b) at (2.4,0) {$b{:}1$};
    \node[od] (c) at (4.8,0) {$c{:}1$};
    \draw[->,bend left=25] (a) to (b);
    \draw[->,bend left=25] (b) to (a);
    \draw[->] (c) to (b);
    \draw[->] (c) edge[loop right] (c);
  \end{tikzpicture}
  \caption{A parity game. Circles belong to Even, boxes to Odd; the number is the priority.
  From $a$ and $b$ the only play is $abab\ldots$, whose largest recurring priority is $2$, so Even
  wins. From $c$, Odd can stay at $c$ forever (priority $1$), so Odd wins.}
  \label{fig:game}
\end{figure}
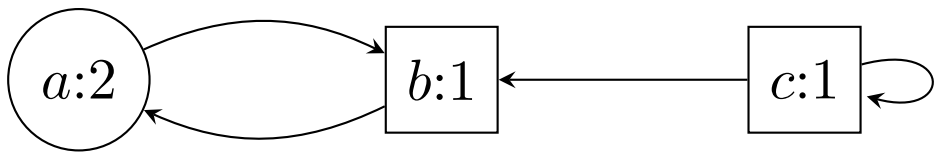

\paragraph{Parity games.}
Model checking the $\mu$-calculus is equivalent to solving \emph{parity games}~\cite{EJ91,Jurdzinski98}.
A parity game is played on a directed graph whose vertices are split between two players,
\emph{Even} and \emph{Odd}. A token sits on a vertex; the player who owns that vertex moves it
along an outgoing edge (we assume every vertex has one), and the play continues forever. Each vertex carries a \emph{priority},
a natural number, and Even wins a play if the largest priority that occurs infinitely often
is even. \emph{Solving} a game means computing the \emph{winning region} of Even: the set of
vertices from which Even has a strategy that wins every play, whatever Odd does. (Parity games
are determined~\cite{EJ91}, so every other vertex is winning for Odd.) Figure~\ref{fig:game}
shows a small game.

The winning region is a nested fixpoint. For a set $S$ of vertices, let $\mathrm{CPre}(S)$,
the \emph{controllable predecessor} of $S$, be the set of vertices from which Even can force
the token into $S$ in one move: the Even vertices with some successor in $S$, together with
the Odd vertices all of whose successors are in $S$. For the game of Figure~\ref{fig:game},
whose priorities are $1$ and $2$, Even's winning region is
\[
  W \;=\; \nu Z.\,\mu Y.\;\mathrm{CPre}\bigl((P_2\cap Z)\cup Y\bigr),
\]
where $P_2=\{a\}$ is the set of vertices with priority $2$. Here $\mu Y.\,\varphi(Y)$
denotes the least set $Y$ with $Y=\varphi(Y)$, and $\nu Z.\,\psi(Z)$ the greatest set $Z$
with $Z=\psi(Z)$; both exist because the functions involved are monotone. The inner fixpoint
is computed with $Z$ held fixed, so its result is a function of $Z$, and the outer fixpoint
is taken of that function. Read from the inside out, $\mu Y$ is the set of vertices from which
Even can force a visit to a priority-$2$ vertex in $Z$, and $\nu Z$ keeps only those vertices
from which this can be repeated forever.

Both fixpoints are computed by iteration (Section~\ref{sec:prelims} works this example
through). A game whose priorities are $1,\dots,d$ gives a formula with $d$ alternating
fixpoints, and
every step of an outer iteration restarts the iterations inside it. Done naively, this costs
about $n^d$ applications of $\mathrm{CPre}$ on a game with $n$ vertices.

\paragraph{Counting queries.}
We work in the \emph{black-box model}~\cite{Parys13,ANP21}. The algorithm does not get to look
at the game graph or at the formula that defines the one-step function $f$ (for games,
$\mathrm{CPre}$ combined with the priority sets). It may only choose sets, apply $f$ to them
and look at the resulting set. Each application is a \emph{query}, and the cost of an
algorithm is its number of queries. This abstracts one aspect of symbolic algorithms,
which also perform other set operations and use space to store sets~\cite{CDHS18}.

Queries are a proxy for running time, and the relation is worth stating. The running time
is the number of queries times the cost of one query, plus the algorithm's own bookkeeping
between queries. For the tabled algorithm of our second result, the bookkeeping is $O(d)$
set operations and table accesses per query. For the algorithm of our main result it is
exponential in $n$. For an explicitly given game, one application of $\mathrm{CPre}$
takes time polynomial in the size of the game, so a polynomial bound on queries, together
with polynomial bookkeeping, gives a polynomial bound on time. For BDDs, the cost of one application depends on the sizes of the
diagrams involved, and the query count measures the number of expensive steps rather than
bounding the time.

\subsection{What was known, and what was not}

Browne, Clarke, Jha, Long and Marrero~\cite{LBCJM94,BCJLM97} (BCJLM) gave an algorithm that
saves work by \emph{tabling}: it remembers the last value of every inner least fixpoint and
restarts from that value rather than from scratch, which brings the cost down to about
$n^{d/2}$ queries.

Several quasi-polynomial algorithms for parity games appeared from 2017
onwards~\cite{CJKLS22,JL17,Lehtinen18,Parys19}. Czerwi\'nski et al.~\cite{CDFJLP19}
showed that safety automata that are strong separators contain \emph{universal trees}.
Jurdzi\'nski, Morvan and Thejaswini~\cite{JMT22} explained the role of universal trees
in recursive algorithms.

ANP's asymmetric evaluator fixes an ordered tree $V$ in advance. At a node with $k$
children, a greatest-fixpoint iteration takes $k$ steps, one per child. Each step
evaluates the inner levels along that child's subtree. ANP's worklist algorithm makes
between $|V|$ and $(1+nd)|V|$ queries, where $|V|$ counts the leaves
of $V$~\cite[Lemma~3.6]{ANP21}. For correctness on all expressions with $h$ fixpoints
of each kind, an equitable tree $V$ (all leaves at the same depth) must be
\emph{universal}, meaning that every tree of height $h$
with at most $n$ leaves, all at depth $h$, embeds in it~\cite[Thm.~5.1]{ANP21}.
ANP exhibit a formula $\FT$ for each such tree $T$. Its dual $\FTd$ forces $T$ to
embed in the tree controlling the greatest fixpoints.

A universal tree needs at least $\binom{\lfloor\lg n\rfloor+h-1}{\lfloor\lg n\rfloor}$
leaves~\cite{CDFJLP19}. For $h=\Theta(n)$ this gives a quasi-polynomial lower bound
on the worklist algorithm's query count. Using succinct universal trees~\cite{JL17},
ANP obtain a polynomial query bound for $d=O(\lg n)$ and a bound of
$n^{\lg(d/\lg n)+O(1)}$ for $d>\lg n$~\cite{ANP21}.
This lower bound concerns ANP's prescribed evaluators. For arbitrary black-box
algorithms, Parys states a lower bound of only $\Omega(n^2/\lg n)$ queries, already for
two alternating fixpoints~\cite{Parys13}.

This leaves a gap between a quasi-polynomial lower bound for one class of algorithms and the
almost quadratic lower bound stated for all of them. In ANP's asymmetric worklist algorithm,
the tree fixes the greatest-fixpoint steps and each leaf is queried at least once.
ANP also describe adaptive pruning for their symmetric scheme~\cite[Remark~3.3]{ANP21}.
BCJLM's algorithm stops an iteration as soon as its value repeats and reuses earlier
results. Nothing was known about how adaptive algorithms fare
on ANP's hard formulas. The question matters for the following reason. If the formulas were
hard for adaptive algorithms too, they would be strong evidence that quasi-polynomial is the
right answer for set-based algorithms. If they are not, then any super-polynomial lower bound
for set-based algorithms will need new instances, ones that defeat adaptivity and tabling as
well. Theorem~\ref{thm:poly} closes the gap from above: in the query model, no instances
are hard. A super-polynomial lower bound can hold only for restricted algorithms, for
example tabled evaluators, or symbolic algorithms whose sets and control memory are both
bounded (Section~\ref{sec:discussion}).

\subsection{Contributions}

\paragraph{1. Polynomially many queries suffice.}
Theorem~\ref{thm:poly} uses at most $2n\lceil n\log_2(nd+2)\rceil$ queries for every
monotone one-step function. Borrowing an idea from games in which future rewards are
discounted~\cite{Jurdzinski98,ZP96}, in the form where the discount depends on the
priority (as in Fijalkow's Lean proof~\cite{Fijalkow26}), the proof assigns one number
to each state. The
resulting update on real vectors brings any two vectors closer together by a fixed
factor (it is a \emph{contraction}), so it has a unique fixed point, and the coordinates
of that point above $1/2$ are exactly the states in the answer. One query, with one
threshold set of states per variable, tests for one state whether the update's value there lies above a
threshold, and at most $2n$ such queries tell which coordinates the update raises,
lowers or leaves unchanged at a given point. The fixed
point is one of at most $(nd+2)^n$ candidates that can be listed in advance, and each
round of $2n$ queries rules out at least half of them. For parity games with known
priority sets, $2n+2$ queries even determine the one-step function
(Theorem~\ref{thm:games}). The first version of this paper stated that numeric methods
of this kind do not apply to the set-based model and that the query question remained
open. That was wrong: we overlooked that set queries can supply the comparisons a numeric
search needs (Section~\ref{sec:discussion}). The search still computes with numbers
between queries, so it leaves open the symbolic question of
Section~\ref{sec:discussion}, in which the controller's memory is charged.

\paragraph{2. ANP's dual expressions are easy for a natural adaptive algorithm.}
Our second result is Theorem~\ref{thm:main}. It concerns the tabled algorithm of BCJLM combined
with ANP's \emph{warm start}: each greatest-fixpoint iteration starts from the value passed
down by the enclosing level, rather than from the set of all states. We call this algorithm
\BCJLM{}+warm.

\begin{theorem}[informal version of Theorem~\ref{thm:main}]
  Let $T$ be a tree of height $h\ge1$ whose $n\ge2$ leaves all have the same depth,
  and take its leaves as states. Then \BCJLM{}+warm evaluates the dual $\FTd$ of ANP's
  hard formula for $T$ correctly with at most $h(h+1)n-h^2$ queries.
  Equality holds if and only if $T$ is a broom.
\end{theorem}

ANP call a tree whose leaves all have the same depth \emph{equitable}. A \emph{broom} is the tree whose
root has $n$ children and whose other internal nodes have one child each
(Figure~\ref{fig:trees}). The dual $\FTd$ targets the greatest-fixpoint iterations,
which are the ones the tree controls (Section~\ref{sec:instances}). On these duals,
ANP's asymmetric worklist algorithm with a universal tree makes at least one query
per leaf of that tree, a quasi-polynomial lower bound when $h=\Theta(n)$.
\BCJLM{}+warm needs $O(nh^2)$, and unlike the algorithm of Theorem~\ref{thm:poly} it
does only $O(d)$ set operations between queries. On the broom with $n=16$ and $h=6$, it used $636$
queries, compared with $5{,}766$ for the warm start alone and $1{,}146{,}614$ for
tabling alone (Section~\ref{sec:experiments}).

Why does the algorithm do so well? On these duals, each reuse of a stored value has the
same effective cap and bound as when the value was computed, so confirming it costs a single
evaluation of the level below. This lets us read the number of queries off a drawing of $T$
(Section~\ref{sec:main}).

\paragraph{3. Machine-checked proofs.}
Theorems~\ref{thm:poly} and~\ref{thm:games} are formalised in Lean~4 with Mathlib. The
proofs use no results beyond Mathlib; the main background theorems are Banach's fixed
point theorem, compactness of the unit cube and Knaster--Tarski. A separate audit checked that the Lean statements say what
the theorems say. Theorem~\ref{thm:main} is formalised too. On $\FTd$ the algorithm
returns the exact nested fixpoint, the number of queries is at most
$h(h+1)n-h^2$, and for $n\ge2$ equality holds exactly on brooms. The Lean development
contains two independent proofs of the bound. Section~\ref{sec:lean} explains how the formal
statements match Theorem~\ref{thm:main}, so that a reader can trust the result without
reading the proofs. Lean's correctness theorem for the general lazy evaluator,
\texttt{EVu\_value}, assumes
a chain-length bound and a Boolean marking \texttt{univ} that marks the root. At every
marked call in \texttt{Occ}, the table-free value must equal the capped exact value.
Starting at the root, \texttt{Occ} includes every child in each table-free
$\nu$-sequence and every $\mu$-body argument at or below the table-free least fixpoint
(Section~\ref{sec:lazy}).

\paragraph{4. Tabled evaluation on parity games.}
Theorem~\ref{thm:main} gives a bound for ANP's duals. To see how tabled evaluation
behaves on parity games, we ran BCJLM, \BCJLM{}+warm and three variants with a skip
rule on sixteen hard families from the benchmark generators of Oink~\cite{vD18Oink}
and PGSolver~\cite{FL09} (Section~\ref{sec:experiments}). On several counter families,
the local growth exponent of the query count for \BCJLM{}+warm rose over the measured
range. These measurements do not determine the asymptotic growth rate. We also study
the \emph{footprint}, which counts distinct contexts visited over the whole run and
does not measure peak memory.
Merging remembered situations to save state is tempting. We show that one natural way of
doing so gives wrong answers, already on parity games. Combine a ``skip'' rule, which
re-enters a child after an enclosing value has decreased, with reuse of stored results
keyed only by position in the iteration: on a 15-vertex game this returns a wrong winning
region (Section~\ref{sec:sharing}). Position keys alone, as in plain tabled evaluation,
are sound.

\paragraph{Roadmap.}
Section~\ref{sec:prelims} introduces fixpoints, trees, ANP's algorithms and the tabled
algorithm, with a running example. Section~\ref{sec:poly} proves the main result,
Theorem~\ref{thm:poly}, and Theorem~\ref{thm:games}, and discusses the work between
queries. Section~\ref{sec:instances} describes ANP's hard
formulas and shows that, on them, every set that occurs can be described by a single number.
Section~\ref{sec:main} proves the theorem on tabled evaluation; it opens with a roadmap of
the proof.
Section~\ref{sec:lean} describes the Lean formalisation and why its statements match ours.
Section~\ref{sec:lazy} covers the lazy universal-tree evaluator, and
Section~\ref{sec:sharing} the two sources of hardness and the unsoundness of cheap sharing.
Section~\ref{sec:experiments} reports the experiments, Section~\ref{sec:related} discusses
related work, and Section~\ref{sec:discussion} concludes with the explicit versus symbolic
question and open problems.

%% file: sections/prelims.tex
\section{Background}\label{sec:prelims}

This section fixes the notation. Each definition is followed by its intuition and, where
useful, by the game of Figure~\ref{fig:game} or by the running example introduced in
Section~\ref{sec:instances}.

\subsection{Nested fixpoints}

\paragraph{The lattice $\B^n$.}
Let $\B=\{0,1\}$. We identify a subset of $\{1,\dots,n\}$ with its characteristic vector, so
$\B^n$ is the set of all subsets of an $n$-element set (for games: sets of vertices), ordered
by inclusion. We write $\le$ for inclusion, $\wedge$ and $\vee$ for intersection and union, $0$
for the empty set and $1$ for the full set. A function $g\colon\B^n\to\B^n$ is
\emph{monotone} if $x\le y$ implies $g(x)\le g(y)$; $\mathrm{CPre}$ is an example.

\paragraph{Least and greatest fixpoints.}
A monotone $g$ has a least fixpoint, written $\mu x.\,g(x)$, and a greatest one, written
$\nu x.\,g(x)$ (Knaster--Tarski). The notation is that of a binder, like $\lambda x.\,e$:
"$\mu x.$" introduces the variable $x$, and the expression after the dot is its scope. Both
fixpoints can be computed by \emph{Kleene iteration}: $\mu x.\,g(x)$ is the limit of
$0\le g(0)\le g(g(0))\le\cdots$ and $\nu x.\,g(x)$ the limit of $1\ge g(1)\ge\cdots$. In
$\B^n$ each iteration stabilises within $n$ steps, since every strict step adds or removes
at least one element. Intuitively, $\mu$ describes what can be reached in finitely many
steps, and $\nu$ what can be maintained forever.

\paragraph{Nested fixpoint expressions.}
Let $f\colon(\B^n)^d\to\B^n$ be monotone in each argument, and let
$\theta_1,\dots,\theta_d\in\{\mu,\nu\}$. The expression
\[
  \theta_d x_d.\;\theta_{d-1}x_{d-1}.\;\cdots\;\theta_1 x_1.\;f(x_1,\dots,x_d)
\]
is read from the outside in: for each fixed value of $x_d$, the inner expression
$\theta_{d-1}x_{d-1}\ldots f$ is a monotone function of $x_d$, and its $\theta_d$-fixpoint is
the value. So $x_d$ is the outermost variable, and we list the \emph{prefix} outermost first,
$\Theta=\langle\theta_d,\dots,\theta_1\rangle$. The game formula of the introduction is the
case $d=2$, $\Theta=\langle\nu,\mu\rangle$, $x_2=Z$, $x_1=Y$ and
$f(x_1,x_2)=\mathrm{CPre}((P_2\wedge x_2)\vee x_1)$. For a game with priorities $0..p$
(after compression, every level present, possibly with empty priority classes)
the standard formula has one variable per priority, with $\nu$ for even and $\mu$ for odd
priorities and the largest priority outermost~\cite{EJ91,Zielonka98}. Evaluating it
naively restarts every inner iteration at every outer step.

On the game of Figure~\ref{fig:game} the iteration runs as follows. The outer $\nu Z$ starts
from all vertices, $Z_0=\{a,b,c\}$. With $Z=Z_0$ the inner $\mu Y$ iterates
$Y=\emptyset,\{b\},\{a,b\}$ and stops, so $Z_1=\{a,b\}$. A second outer round, with
$Z=Z_1$, gives the same inner result, so $Z_2=Z_1=W$: Even wins from $a$ and $b$.

Following ANP, an \emph{expression} is a triple $F=(\Theta,f,(A,B))$ with bounds $A\le B$,
and its value is
\[
  \|F\| \;=\; \theta_d x_d\ldots\theta_1 x_1.\;A\vee\bigl(B\wedge f(x_1,\dots,x_d)\bigr).
\]
The bounds confine every value to the interval between $A$ and $B$. With $(A,B)=(0,1)$
they have no effect. They exist so that an algorithm can pass information about the
outer variables down to the inner ones, which is the warm start below. We write
$f\triangleright a$ (read "$f$ applied to $a$") for the function of $d-1$ arguments
obtained by fixing the outermost argument $x_d$ to $a$; this is ANP's notation.

\paragraph{The black-box model.}
An algorithm learns about $f$ only by evaluating it on arguments of its choice; each
evaluation is a \emph{query}. Its cost is the number of queries. The operations on
sets themselves (intersections, comparisons) are free. For a game, a query is one
application of $\mathrm{CPre}$ to a set built from the current values of the variables, which
is exactly the expensive operation of a symbolic model checker. The measure goes back to Long et
al.~\cite{LBCJM94} and Browne et al.~\cite{BCJLM97}; we follow the formulation of
Parys~\cite{Parys13} and ANP~\cite{ANP21}.

\subsection{Trees and universal trees}

\paragraph{Ordered trees.}
We write $\langle\rangle$ for the tree with a single node (a leaf), and
$\langle T_1,\dots,T_k\rangle$ for the tree whose root has the subtrees $T_1,\dots,T_k$ as
its children, in this order. The \emph{width} $|T|$ is the number of leaves. $T$ is
\emph{equitable} if all leaves have the same depth, its \emph{height}.

\paragraph{Embedding.}
$T$ \emph{embeds} in $U$ if $T$ can be obtained from $U$ by deleting subtrees, keeping the
order. Formally, the leaf $\langle\rangle$ embeds in every tree (the base case), and
$\langle T_1,\dots,T_k\rangle$ embeds in $\langle U_1,\dots,U_p\rangle$ if there are indices
$j_1<\dots<j_k$ such that each $T_i$ embeds in $U_{j_i}$. A tree $U$ is
\emph{$(n,h)$-universal} if it is equitable of height $h$ and every equitable tree of height
$h$ and width at most $n$ embeds in it.

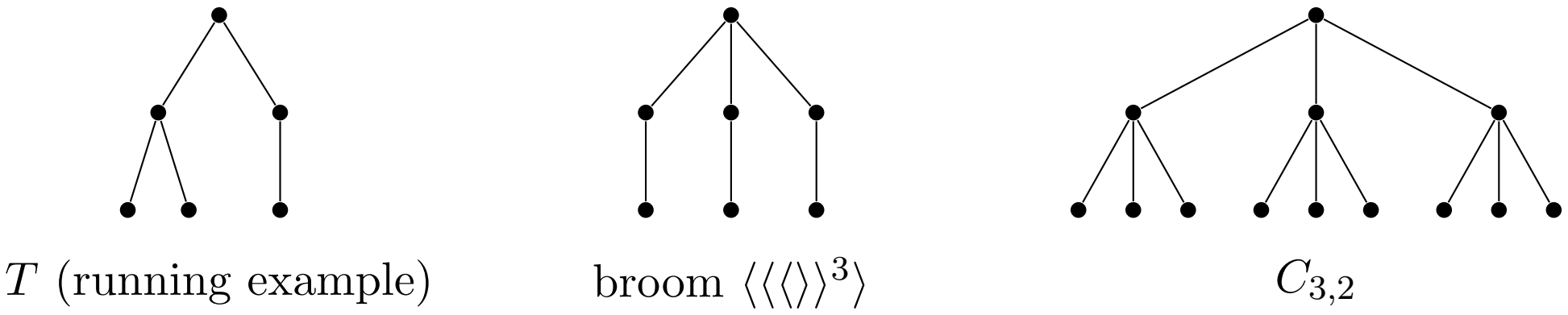
\begin{figure}[t]
  \centering
  \begin{tikzpicture}[level distance=8mm, every node/.style={circle,fill,inner sep=1.3pt},
      level 1/.style={sibling distance=10mm}, level 2/.style={sibling distance=5mm}]
    \node {} child {node {} child {node {}} child {node {}}} child {node {} child {node {}}};
    \node[draw=none,fill=none,font=\small] at (0,-2.2) {$T$ (running example)};
    \begin{scope}[xshift=4.2cm, level 1/.style={sibling distance=7mm}]
      \node {} child {node {} child {node {}}} child {node {} child {node {}}}
               child {node {} child {node {}}};
      \node[draw=none,fill=none,font=\small] at (0,-2.2) {broom $\langle\langle\langle\rangle\rangle^3\rangle$};
    \end{scope}
    \begin{scope}[xshift=9.0cm, level 1/.style={sibling distance=15mm}, level 2/.style={sibling distance=4.5mm}]
      \node {} child {node {} child {node {}} child {node {}} child {node {}}}
               child {node {} child {node {}} child {node {}} child {node {}}}
               child {node {} child {node {}} child {node {}} child {node {}}};
      \node[draw=none,fill=none,font=\small] at (0,-2.2) {$C_{3,2}$};
    \end{scope}
  \end{tikzpicture}
  \caption{Three equitable trees of height $2$. The running example $T$ has width $3$; it embeds
  in $C_{3,2}$ (delete one child of the first and two of the second root child, and the third
  root child). The broom is the worst case of Theorem~\ref{thm:main}.}
  \label{fig:trees}
\end{figure}

\paragraph{Examples.}
The \emph{complete tree} $C_{n,h}$, in which every internal node has $n$ children, is
$(n,h)$-universal: it has $n^h$ leaves. Much smaller universal trees exist, going back to the
succinct progress measures of Jurdzi\'nski and Lazi\'c~\cite{JL17}. The \emph{succinct tree}
$S_{n,h}$ used by ANP puts one large child in the middle, $S_{n,h-1}$, and to its left and
right the children of $S_{\lfloor n/2\rfloor,h}$. Recursively this gives the root $2^{\lfloor\lg n\rfloor+1}-1$
children of rapidly decreasing size. ANP also use a variant $P_{n,h}$, with $\lfloor n/2\rfloor$
copies of $P_{\lfloor n/2\rfloor,h-1}$ on each side of $P_{n,h-1}$. Every $(n,h)$-universal tree
has at least $\binom{\lfloor\lg n\rfloor+h-1}{\lfloor\lg n\rfloor}$ leaves~\cite{CDFJLP19},
which is super-polynomial in $n$ when $h$ grows faster than $\lg n$, and
quasi-polynomial when moreover $h$ is at most polynomial in $n$.
Figure~\ref{fig:trees} shows small examples.

\subsection{Tree-driven evaluation}

ANP evaluate an expression \emph{along a tree} $V$ whose height is the number of $\nu$'s in
the prefix, written $|\Theta|_\nu$. The idea: a $\nu$-iteration is not run until it
stabilises. Instead it performs exactly one step per child of the current tree node, and the
inner levels of each step are evaluated along that child's subtree. $\mu$-iterations are run
to completion. The \emph{asymmetric value} $\|F\|_V$, as defined by ANP~\cite{ANP21}, is
given by recursion on $\Theta$:
\begin{itemize}
\item if $\Theta$ is empty, $\|F\|_V=A\vee(B\wedge f())$;
\item if $\Theta=\langle\mu\rangle\cdot\Theta'$, then $\|F\|_V$ is the least fixpoint of
  $x\mapsto\|(\Theta',f\triangleright x,(A,B))\|_V$;
\item if $\Theta=\langle\nu\rangle\cdot\Theta'$ and $V=\langle V_1,\dots,V_p\rangle$, put
  $B_0=B$ and $B_j=\|(\Theta',f\triangleright B_{j-1},(A,B_{j-1}))\|_{V_j}$ for
  $j=1..p$; then $\|F\|_V=B_p$.
\end{itemize}
In the third case the $\nu$-iteration starts at the bound $B$, and each step passes the
current value $B_{j-1}$ down as the new upper bound of the inner expression. This is the
\emph{warm start}, our name for the
updated upper bound of ANP's Section~3.2~\cite{ANP21}. It is sound because a greatest fixpoint
below $B_{j-1}$ never needs to look above it, and it lets inner levels start from an
already-reduced set.

Over the game of Figure~\ref{fig:game}, with $V=\langle\langle\rangle\rangle$ (one $\nu$-step),
the value is $Z_1=\{a,b\}$. That happens to be correct, because the outer iteration
stabilises after one step. On a game that needs two outer steps, one child is too few and
the value is too large. ANP show that this is the only thing that can go wrong.

\begin{theorem}[ANP~\cite{ANP21}, Lemmas~3.4 and~3.6 and Thm.~5.1(2)]\label{thm:anp}
  If $V$ is $(n,|\Theta|_\nu)$-universal, then $\|F\|_V=\|F\|$ for every expression $F$ over
  $\B^n$. Conversely, if an equitable tree $V$ of height $h$ has $\|F\|_V=\|F\|$ for all
  expressions with
  $|\Theta|_\mu=|\Theta|_\nu=h$ and bounds $(0,1)$, then $V$ is $(n,h)$-universal.
  For bounds $(0,1)$, ANP's worklist algorithm computes $\|F\|_V$ with between
  $|V|$ and $(1+nd)|V|$ queries.
\end{theorem}

The worklist algorithm evaluates one equation per leaf in its first round.
The tree fixes this minimum cost before $f$ is seen. Later rounds depend on which
values change. The lower bound thus concerns the prescribed worklist algorithm.

\subsection{Tabled evaluation with warm start}\label{sec:tabled}

We take the tabled algorithm of Browne et al.~\cite{BCJLM97} as our starting point. The
evaluator we analyse is a variant of it: it tables only the $\mu$-levels, stops each
iteration early once its value is confirmed, caps each $\nu$-iteration at $n$ steps, and
passes the updated bounds inward
as ANP do (the warm start). We call this variant \BCJLM{}+warm; it
is ``the tabled algorithm'' of the introduction and of Theorem~\ref{thm:main}.
(Browne et al.\ give two related schedules: a one-sided one that saves $\mu$-values and
runs the full $\nu$-schedule, and a general one that stops both kinds of iteration on
convergence and saves both kinds of values~\cite[Sections~3.2--3.5]{BCJLM97}.) It differs
from ANP's evaluation in two ways.
It stops a $\nu$-iteration as soon as a step confirms the current value (adaptivity). And
it \emph{tables} the $\mu$-levels: every $\mu$-iteration remembers its last result and, when
it is next entered, starts from that result instead of from $0$. The table key records where
the computation is: the position in the prefix and, for each enclosing $\nu$-iteration, how
many steps it has taken.

Algorithm~\ref{alg:ev} gives the evaluator in the general form of our Lean development,
run along a tree $V$. A call $\mathrm{EV}(p,\mathit{env},B,V,\pi)$ evaluates the expression
from prefix position $p$ inwards. Positions are counted from the outside, so position $p$
holds the binder $\theta_{d+1-p}$ and position $1$ is the outermost one;
$\mathit{env}$ holds the values of the outer variables, outermost first (so the query
$f(\mathit{env})$ sets $x_d$ to the first entry, $x_{d-1}$ to the second, and so on),
$B$ is the current upper bound, $V$ is the current tree node, and $\pi$ is the path of child
indices from the root of the tree to $V$, which serves as the table key.

\begin{algorithm}[t]
\caption{Tabled evaluation with warm start along a tree $V$.}\label{alg:ev}
\begin{algorithmic}[1]
\Function{EV}{$p,\mathit{env},B,V,\pi$}
  \If{$p>d$} \Comment{all variables have values: one query}
    \State \Return $B\wedge f(\mathit{env})$
  \ElsIf{$\theta_{d+1-p}=\nu$} \Comment{$V=\langle V_1,\dots,V_k\rangle$}
    \State $\mathit{cur}\gets B$ \Comment{warm start}
    \For{$j=1,\dots,k$}
      \State $\mathit{new}\gets\Call{EV}{p+1,\ \mathit{env}\cdot\mathit{cur},\ \mathit{cur},\ V_j,\ \pi\cdot j}$
      \If{$\mathit{new}=\mathit{cur}$ \textbf{and} $V_j$ is universal}
        \State \Return $\mathit{cur}$ \Comment{confirmed: stop early}
      \EndIf
      \State $\mathit{cur}\gets\mathit{new}$
    \EndFor
    \State \Return $\mathit{cur}$
  \Else \Comment{$\theta_{d+1-p}=\mu$}
    \State $x\gets B\wedge\mathrm{table}[p,\pi]$ \Comment{$0$ if there is no entry}
    \Repeat
      \State $x_{\mathrm{old}}\gets x$; \quad $x\gets\Call{EV}{p+1,\ \mathit{env}\cdot x,\ B,\ V,\ \pi}$
    \Until{$x=x_{\mathrm{old}}$}
    \State $\mathrm{table}[p,\pi]\gets x$
    \State \Return $x$
  \EndIf
\EndFunction
\end{algorithmic}
\end{algorithm}

\paragraph{Over the complete tree.}
With $V=C_{n,h}$, every child is universal and has $n$ children itself, so each
$\nu$-iteration is plain Kleene iteration from its bound, stopped at the first repetition
or after $n$ steps, whichever comes first, and $\pi$ records the iteration counts of the enclosing $\nu$-loops.
This is the variant of the algorithm of Browne et al.\ described above. It needs no
universal tree in any essential way: $C_{n,h}$ is only a bookkeeping device for the
iteration counts and is never built. \BCJLM{}+warm is correct for every
expression: BCJLM argue that tabling is sound for their schedules~\cite{BCJLM97}, the warm
start over the universal tree $C_{n,h}$ is sound by Theorem~\ref{thm:anp}, and for the
combination we rely on the argument below. For Algorithm~\ref{alg:ev} in general, Lean's
\texttt{EVu\_value} assumes a chain-length bound and starts with an empty table and
upper bound $\top$, with bounds absorbed as in Corollary~\ref{cor:separation}.
The Boolean marking \texttt{univ} must mark the root. At every marked call in
\texttt{Occ}, the table-free value must equal the capped exact value. From the root,
\texttt{Occ} includes all children in each table-free $\nu$-sequence and the body of
each $\mu$-call at every argument at or below its table-free least fixpoint.
For universal subtrees we appeal to ANP's Lemma~3.4 (Section~\ref{sec:lazy}).
For $\FTd$, Lean proves correctness outright (Section~\ref{sec:lean}).

%% file: sections/poly.tex
\section{Polynomially many queries suffice}\label{sec:poly}

This section proves the main result: in the black-box model, every nested fixpoint
expression over $\B^n$ can be evaluated with $O(n^2\log(nd+2))$ queries. The algorithm
is adaptive, but it is not efficient: between queries it does work exponential in $n$.
The model allows this, because only queries are counted (Section~\ref{sec:prelims}).
Section~\ref{sec:polytime} discusses the time question.

\begin{theorem}\label{thm:poly}
  For all $n\ge1$, $d\ge0$ and $\theta_1,\dots,\theta_d\in\{\mu,\nu\}$ there is a
  query algorithm that, for every monotone $f\colon(\B^n)^d\to\B^n$, returns
  $\theta_dx_d\ldots\theta_1x_1.\,f(x_1,\dots,x_d)$ after at most
  \[
    2n\,\bigl\lceil n\log_2(nd+2)\bigr\rceil \;=\; O\bigl(n^2\log(nd+2)\bigr)
  \]
  queries.
\end{theorem}

The algorithm knows $n$, $d$ and the binders $\theta_i$; only $f$ is hidden. The
bound also holds for expressions with bounds $(A,B)$: the reply $A\vee(B\wedge f(S))$
is formed from one query to $f$, and $A\vee(B\wedge f)$ is again monotone. So below we
take $(A,B)=(0,1)$.

For comparison, Parys~\cite[Theorem~1.3]{Parys13} states a lower bound of
$\Omega(n^2/\lg n)$ queries for expressions in which the binders alternate, and ANP
repeat it~\cite{ANP21}. If that bound holds, Theorem~\ref{thm:poly} is within a factor
$O(\log n\cdot\log(nd+2))$ of optimal for such expressions. We do not rely on it. Without
alternation far fewer queries suffice: equal neighbouring binders can be merged, a single
binder needs at most $n$ iterations, and $d=0$ needs one query.

For parity games the one-step function has a special form, and far fewer queries
suffice. Here $\mathrm{CPre}_G$ is the controllable predecessor of a game graph $G$
(Section~\ref{sec:intro}).

\begin{theorem}\label{thm:games}
  Let $P_1,\dots,P_d$ be known sets that together cover the $n$ states. Suppose the
  algorithm is promised that
  $f(x_1,\dots,x_d)=\mathrm{CPre}_G\bigl(\bigcup_i(P_i\wedge x_i)\bigr)$ for some game
  graph $G$ whose edges and owners are unknown. Then $2n+2$ queries determine $f$
  exactly, and hence the value of the expression, whatever $d$ and the binders are.
\end{theorem}

\begin{proof}
On a query whose arguments all equal a set $U$, the reply is $\mathrm{CPre}_G(U)$,
because the $P_i$ cover the states. Ask for $\mathrm{CPre}_G(\emptyset)$,
$\mathrm{CPre}_G(1)$, and, for each state $k$, for $\mathrm{CPre}_G(\{k\})$ and
$\mathrm{CPre}_G(1\setminus\{k\})$. This is $2n+2$ queries. Fix a state $j$ with
successor set $N_j$. If $j\in\mathrm{CPre}_G(\emptyset)$, then $j$ is an Odd vertex without
successors and row $j$ of $f$ is always $1$. If $j\notin\mathrm{CPre}_G(1)$, then $j$ is an
Even vertex without successors and row $j$ is always $0$. Otherwise $N_j\ne\emptyset$.
Let $A_j$ be the set of $k$ with $j\in\mathrm{CPre}_G(\{k\})$ and $B_j$ the set of $k$ with
$j\notin\mathrm{CPre}_G(1\setminus\{k\})$. If $j$ is Even with at least two successors, then
$(A_j,B_j)=(N_j,\emptyset)$. If $j$ is Odd with at least two successors, then
$(A_j,B_j)=(\emptyset,N_j)$. If $j$ has one successor $k$, then $A_j=B_j=\{k\}$, and
for either owner $j\in\mathrm{CPre}_G(U)$ if and only if $k\in U$. In every case row $j$
of $\mathrm{CPre}_G$ is determined, and with the known $P_i$ so is $f$. The value is then
computed without further queries.
\end{proof}

The reconstruction itself is cheap: the $2n+2$ replies give a description of every row
by direct inspection. Computing the value from that description is then an explicit
problem. When the $P_i$ partition the states and the binders alternate, as in a parity
game, the recovered rows form an explicit game (on a row with a single successor either
owner may be chosen; a state without successors, whose row is constant, gets a self-loop
won by the opponent of its stuck owner, and the answer is read on the original states),
which can be solved in polynomial time by Fijalkow's reported Lean proof~\cite{Fijalkow26}. We make
no such claim for overlapping covers or arbitrary binder sequences.

The rule that maps the variables to the target set must be part of the promise; the
probes alone cannot tell, for example, $\mathrm{CPre}_G(\bigcup_i P_i\wedge x_i)$ from
$\mathrm{CPre}_G(x_1\vee(P_2\wedge x_2))$. If the priority sets $P_i$ are hidden, the
$2n+2$ probes still determine $\mathrm{CPre}_G$ but not $f$; Theorem~\ref{thm:poly}
then still applies. Theorem~\ref{thm:games} concerns the value $\|F\|$, not winning
strategies.

\subsection{The idea}\label{sec:poly-idea}

The proof of Theorem~\ref{thm:poly} replaces the nested fixpoint by a single fixed point
of a map $T$ on real vectors $x\in[0,1]^n$, one number per state. The map $T$ is a
\emph{contraction}: it brings any two points closer together by a fixed factor. So $T$
has exactly one fixed point $x^*$. The construction uses discounts, or stopping probabilities, that depend on the
priority, with base $1/(8n)$ as in Fijalkow's Lean proof for games~\cite{Fijalkow26};
the ordinary chain through mean-payoff games~\cite{Jurdzinski98,ZP96} uses one common
discount instead. Here the discounts are applied to the labelled atoms of an arbitrary
monotone $f$: a state belongs to the nested fixpoint if and only if $x^*_j>1/2$.

Two observations make this usable with queries. First, although $T$ takes real
arguments, one query to $f$ at a suitable \emph{level set} reveals whether $T_j(a)$ lies
above a threshold, for one coordinate $j$ and one threshold. Two such tests per
coordinate give the direction in which $T$ moves a point $a$,
$\operatorname{sgn}(T(a)-a)$, so the direction costs $2n$ queries. In general a single
query cannot give the whole direction: with the two states and binders of the example
after Lemma~\ref{lem:sep}, at $a=(15,16)/271$, letting each row of $f$ be independently
constant $0$, the projection shown there, or constant $1$ gives monotone functions with
nine different sign vectors at $a$, while one reply has only four possible values.
Second, $x^*$ is one of at most
$(nd+2)^n$ candidate points that can be listed in advance without queries. A point $a$
chosen as a ``median'' of the remaining candidates, together with the direction of $T$
at $a$, rules out at least half of them. After $\lceil n\log_2(nd+2)\rceil$ rounds one
candidate remains.

\subsection{The discounted map}\label{sec:poly-map}

Let $E=\{1,\dots,d\}\times\{1,\dots,n\}$. We identify a tuple $(X_1,\dots,X_d)$ of
sets with the set $S=\{(i,k):k\in X_i\}\subseteq E$ of \emph{atoms}, so the $j$-th
output bit $f_j$ is a monotone Boolean function of $S\subseteq E$. Put
\[
  p_i=(8n)^{\,i-d-1},\qquad
  b_i=\begin{cases}1&\theta_i=\nu,\\0&\theta_i=\mu,\end{cases}\qquad
  \gamma=(8n)^{-d}.
\]
For $d>0$ we have $0<\gamma\le p_i\le 1/(8n)$, and $p_i\le p_m/(8n)$ whenever $i<m$:
the outer variables carry the larger weights. For $x\in\mathbb R^n$ and $(i,k)\in E$
put $z_{ik}(x)=(1-p_i)x_k+p_ib_i$. For $y\in\mathbb R^E$ define
\[
  g_j(y)=\max_{S\subseteq E,\;f_j(S)=1}\;\min_{e\in S}y_e,
  \qquad\text{with }\max\emptyset=0,\ \min\emptyset=1,
\]
and $T(x)=g(z(x))$. Write $Q=[0,1]^n$. (The Lean formalisation seeds every maximum
with $0$ and every minimum with $1$, also for nonempty families, and proves the
properties below on all of $\mathbb R^n$. On $Q$ the two maps agree, because all values
$z_{ik}(x)$ then lie in $[0,1]$; the fixed point and all points at which the search
compares $T$ with its argument lie in $Q$, so this agreement suffices.) Intuitively, $T_j(x)$ is the best value that
the ``Even'' side can guarantee at $j$ by choosing a set $S$ with $f_j(S)=1$, when the
``Odd'' side then picks the worst atom of $S$, and each step towards variable $x_i$ is
discounted by $p_i$ towards $b_i$.

\begin{lemma}\label{lem:T}
  (1) $T$ maps $Q$ into $Q$ and is monotone.
  (2) $\|T(x)-T(x')\|_\infty\le(1-\gamma)\|x-x'\|_\infty$ for all $x,x'$.
  (3) $T$ has exactly one fixed point $x^*$, and $x^*\in Q$.
\end{lemma}

\begin{proof}
Each $z_{ik}$ is nondecreasing and $(1-p_i)$-Lipschitz in the maximum norm, and
$1-p_i\le1-\gamma$. Finite maxima and minima preserve both properties, and the
constants $0$ and $1$ are $0$-Lipschitz. This gives (1) and (2). Two fixed points
$x,x'$ satisfy $\|x-x'\|\le(1-\gamma)\|x-x'\|$, so they are equal. Since $Q$ is closed
and $T(Q)\subseteq Q$, Banach's fixed point theorem gives a fixed point in $Q$.
\end{proof}

\paragraph{What one query reveals.}
For $y\in\mathbb R^E$ and a threshold $t$ let $L_{\ge t}(y)=\{e:y_e\ge t\}$ and
$L_{>t}(y)=\{e:y_e>t\}$.

\begin{lemma}[level sets]\label{lem:level}
  For every $y\in\mathbb R^E$ and every $j$,
  $g_j(y)\ge t\iff f_j(L_{\ge t}(y))=1$ when $0<t\le1$, and
  $g_j(y)>t\iff f_j(L_{>t}(y))=1$ when $0\le t<1$.
\end{lemma}

\begin{proof}
If $g_j(y)\ge t>0$, the maximum is attained by some $S$ with $f_j(S)=1$ and all
$y_e\ge t$ on $S$. Then $S\subseteq L_{\ge t}(y)$ and monotonicity gives
$f_j(L_{\ge t}(y))=1$. Conversely, $L_{\ge t}(y)$ itself is a candidate set whose
minimum is at least $t$ (if it is empty, its minimum is $1\ge t$). The strict version
is the same argument.
\end{proof}

\begin{corollary}[direction queries]\label{cor:signs}
  For $a\in Q$, the sign vector $s=\operatorname{sgn}(T(a)-a)\in\{-1,0,1\}^n$ can be
  computed with at most $2n$ queries.
\end{corollary}

\begin{proof}
Put $y=z(a)$. Whether $T_j(a)>a_j$ is the strict test at $t=a_j$ (and false if
$a_j=1$); whether $T_j(a)\ge a_j$ is the weak test at $t=a_j$ (and true if $a_j=0$).
Each test is one query, at the set $L(y)\subseteq E$ read as a tuple of sets, of which
we read bit $j$.
\end{proof}

The point $a$ must lie in $Q$. Outside $Q$ the thresholds leave the range of
Lemma~\ref{lem:level}, and the tests can report the wrong sign.

\subsection{The candidate points}\label{sec:poly-cand}

A \emph{selection} chooses, for every state $j$, one of the functions $0$, $1$ or
$z_{ik}$ with $(i,k)\in E$. It defines an affine map $L_e(x)_j=e_j(x)$, which is again
$(1-\gamma)$-Lipschitz and so has at most one fixed point. Let $C_0$ be the set of points
of $Q$ fixed by some selection.

\begin{lemma}\label{lem:cand}
  $|C_0|\le(nd+2)^n$, $C_0$ depends only on $n$, $d$ and the binders, and $x^*\in C_0$.
\end{lemma}

\begin{proof}
There are $(nd+2)^n$ selections, each with at most one fixed point; different
selections may fix the same point, so $C_0$ is obtained by listing the selections and
keeping their distinct fixed points. At $x^*$ each
coordinate $T_j(x^*)$ is an empty maximum ($0$), an empty minimum ($1$), or the value
$z_{ik}(x^*)$ of a minimising atom of a maximising set; selecting accordingly fixes
$x^*$.
\end{proof}

\subsection{Reading off the nested fixpoint}\label{sec:poly-decode}

Let $W=\theta_dx_d\ldots\theta_1x_1.\,f$. We show that $W=\{j:x^*_j>1/2\}$. The
argument does not use games. It has a combinatorial part, a certificate lemma, and a
numeric part, which shows that the maximising choices at $x^*$ form a certificate.

\paragraph{Certificates.}
Let $R$ be a set of states and, for each $j\in R$, let $\sigma_j\subseteq E$ satisfy
(C1) $f_j(\sigma_j)=1$ and (C2) every atom $(i,k)\in\sigma_j$ has $k\in R$. Read each
atom $(i,k)\in\sigma_j$ as an edge $j\to k$ with label $i$. The pair $(R,\sigma)$ is an
\emph{Even certificate} if moreover (C3) every nonempty closed walk whose largest label
is $m$ has $\theta_m=\nu$.

\begin{lemma}[certificates]\label{lem:cert}
  If $(R,\sigma)$ is an Even certificate, then $R\subseteq W$.
\end{lemma}

\begin{proof}
By induction on $d$, for all $f$ and $R$. For $d=0$, (C1) says $j\in f()=W$. For
$d\ge1$, let $G(X)=\theta_{d-1}x_{d-1}\ldots\theta_1x_1.\,f(x_1,\dots,x_{d-1},X)$, a
monotone function of $X$ with $W=\theta_dX.\,G(X)$, so $W=G(W)$. Write $f^Y$ for $f$
with $x_d$ fixed to $Y$ ($f\triangleright Y$ in ANP's notation), and $\sigma'_j$ for
$\sigma_j$ without its label-$d$ atoms. If all label-$d$ atoms of $\sigma_j$ have their
target in $Y$, then $f^Y_j(\sigma'_j)=1$ by monotonicity.

If $\theta_d=\nu$, take $Y=R$. Then $(R,\sigma')$ is an Even certificate for $f^R$
(removing edges keeps (C3)), so by induction $R\subseteq G(R)$. A set below its image
lies below the greatest fixpoint, so $R\subseteq W$.

If $\theta_d=\mu$, no closed walk uses a label-$d$ edge. Write $k\prec j$ if some walk
from $j$ to $k$ ends with a label-$d$ edge. This relation is transitive, and by (C3)
irreflexive, hence well founded on the finite set $R$. We show $j\in W$ by induction
along $\prec$. Let $R_j$ be the set of states reachable from $j$ along labels below
$d$; it contains $j$ and is closed under edges with labels below $d$. Every
label-$d$ edge whose source is in $R_j$, even one that ends in $R_j$, ends at some
$k\prec j$, so in $W$ by the induction hypothesis. Hence $(R_j,\sigma')$ is an Even
certificate for $f^W$, and by induction on $d$, $R_j\subseteq G(W)=W$.
\end{proof}

\paragraph{Duality.}
Let $f^\partial_j(S)=1-f_j(E\setminus S)$ and let $\bar\theta$ exchange $\mu$ and $\nu$.
Complementation exchanges least and greatest fixpoints, so the dual expression has value
$1\setminus W$. The dual discounted map, built with $b^\partial_i=1-b_i$, satisfies
$T^\partial(x)=\mathbf 1-T(\mathbf 1-x)$ for $x\in Q$; this follows from
Lemma~\ref{lem:level}, applied at thresholds $t$ and $1-t$. Hence its fixed point is
$\mathbf 1-x^*$. (With the unseeded extrema used here the identity fails outside $Q$,
which is why the proof stays in $Q$.)

\begin{lemma}[separation]\label{lem:sep}
  For every state $j$: if $x^*_j\ge1/4$ then $j\in W$, and if $x^*_j\le3/4$ then
  $j\notin W$. Hence no coordinate of $x^*$ lies in $[1/4,3/4]$, and
  $W=\{j:x^*_j>1/2\}$.
\end{lemma}

\begin{proof}
Write $x=x^*$ and fix $s$ with $x_s\ge1/4$. For each $j$ with $x_j>0$ the maximum
defining $T_j(x)$ is attained; choose $\sigma_j=L_{\ge x_j}(z(x))$, which has
$f_j(\sigma_j)=1$ by Lemma~\ref{lem:level}. Every edge $j\to k$ with label $i$ then
satisfies $x_j\le z_{ik}(x)$, that is,
\[
  x_k-x_j\;\ge\;p_i(x_k-b_i)\;\ge\;
  \begin{cases}-p_i&\theta_i=\nu,\\ p_ix_k\ge0&\theta_i=\mu.\end{cases}
\]
The choices must attain the maximum; arbitrary sets with $f_j=1$ do not satisfy this
inequality.

Let $R$ be the set of states reachable from $s$. Along a shortest path to $k\in R$,
with at most $n-1$ edges, each edge loses at most $1/(8n)$, so
$x_k\ge\frac14-\frac{n-1}{8n}>\frac18$. In particular $x_k>0$, so $\sigma_k$ is defined
on all of $R$, and $(R,\sigma)$ satisfies (C1) and (C2).

Suppose some closed walk in $R$ has largest label $m$ with $\theta_m=\mu$. Keep one
label-$m$ edge $u\to v$ of it and close it by a shortest path from $v$ back to $u$
inside the walk's edges. This gives a simple cycle of length $c\le n$ whose largest
label is still $m$. Sum the inequality around it. The left-hand sides cancel. The kept
edge contributes at least $p_mx_v>p_m/8$, other label-$m$ edges at least $0$, and each
of the at most $c-1$ edges with smaller label at least $-p_m/(8n)$. So
$0>p_m\bigl(\frac18-\frac{c-1}{8n}\bigr)\ge\frac{p_m}{8n}>0$, a contradiction. So
(C3) holds, and Lemma~\ref{lem:cert} gives $s\in W$.

If $x_s\le3/4$, the dual fixed point has $(\mathbf 1-x)_s\ge1/4$, so $s$ is in the
dual value $1\setminus W$ by the first half. The two cases cover $[0,1]$ and overlap
on $[1/4,3/4]$, so no coordinate lies there.
\end{proof}

The bound $1/4$ matters. With $n=d=2$, $\theta_1=\nu$, $\theta_2=\mu$, $f_1=[2\in X_2]$
and $f_2=[1\in X_1]$, the fixed point is $x^*=(15,16)/271$. The maximising choices
contain the cycle $1\to2\to1$ with largest label $2$, a $\mu$, and indeed $W=\emptyset$.

\subsection{The halving search}\label{sec:poly-halving}

For a finite set $C\subseteq Q$ let $\Phi_C(a)=\sum_{c\in C}\|a-c\|_\infty$.

\begin{lemma}[halving]\label{lem:halving}
  Let $C\subseteq Q$ be finite with $x^*\in C$ and $|C|\ge2$, let $a$ minimise $\Phi_C$
  over $Q$, and let $s=\operatorname{sgn}(T(a)-a)$. If $s=0$ then $a=x^*$. Otherwise let
  $C'$ be the set of $c\in C$, $c\ne a$, such that $s_i=\operatorname{sgn}(c_i-a_i)$ at
  every coordinate $i$ where $|c_i-a_i|=\|c-a\|_\infty$. Then $x^*\in C'$ and
  $|C'|\le|C|/2$.
\end{lemma}

\begin{proof}
A minimiser exists because $\Phi_C$ is continuous and $Q$ is compact; it is chosen from
$C$ alone, not from $f$. If $s=0$ then $T(a)=a$, so $a=x^*$. Otherwise $x^*\ne a$. Let
$r=\|x^*-a\|_\infty$ and let $i$ be a coordinate with $|x^*_i-a_i|=r$. By
Lemma~\ref{lem:T}, $|T_i(a)-x^*_i|\le(1-\gamma)r<r$, so $T_i(a)$ lies strictly on the
same side of $a_i$ as $x^*_i$. This holds at every such $i$, so $x^*\in C'$.

For the count, move $a$ a small step $t>0$ in direction $s$. Choose $t$ smaller than
half of each of the following positive numbers: $1$; the room $1-a_i$ when $s_i=1$ and
$a_i$ when $s_i=-1$ (positive, since $T_i(a)\in[0,1]$); every distance $\|c-a\|_\infty$
with $c\in C'$; and, for $c\in C'$ and each coordinate $i$ with
$|c_i-a_i|<\|c-a\|_\infty$, half the gap between the two. Then $a+ts\in Q$. For
$c\in C'$, the coordinates at maximal distance move towards $c$ by $t$ and the others
stay closer, so $\|a+ts-c\|_\infty=\|a-c\|_\infty-t$. Every other $c\in C$ moves away by
at most $t$. Since $a$ minimises $\Phi_C$ over $Q$,
\[
  0\;\le\;\Phi_C(a+ts)-\Phi_C(a)\;\le\;\bigl(|C|-2|C'|\bigr)\,t,
\]
so $|C'|\le|C|/2$.
\end{proof}

\begin{proof}[Proof of Theorem~\ref{thm:poly}]
Start with $C=C_0$, computed without queries (Lemma~\ref{lem:cand}), and with
$k_0=\lceil n\log_2(nd+2)\rceil\ge\lceil\log_2|C_0|\rceil$ rounds. In each round with
$|C|\ge2$, choose $a$ as in Lemma~\ref{lem:halving}, compute $s$ with at most $2n$
queries (Corollary~\ref{cor:signs}), and replace $C$ by $\{a\}$ if $s=0$ and by $C'$
otherwise. With $k$ rounds left, $x^*\in C$ and $|C|\le2^k$, so at the end
$C=\{x^*\}$. Return $\{j:x^*_j>1/2\}$, which is $W$ by Lemma~\ref{lem:sep}. The
algorithm makes at most $2nk_0$ queries, on every run.
\end{proof}

\subsection{Time between queries}\label{sec:polytime}

The algorithm above enumerates $(nd+2)^n$ selections and keeps at most that many
distinct candidate points; the constant selections alone give $2^n$ distinct points, so
its work between queries is exponential in $n$. This is a property of this algorithm, not of the model. An
implementation can compute each candidate by solving a rational linear system for its
selection, and a median by a rational linear program that minimises $\sum_c r_c$
subject to $a\in Q$ and $|a_i-c_i|\le r_c\le1$; the number of candidates is what makes
it slow. (The Lean proof only needs some minimiser, and picks one by choice.) A recent
result gives, under an assumption, an algorithm that is polynomial in both measures.

Chen, Li and Yannakakis~\cite{CLY24} find an approximate fixed point of a max-norm
contraction with polynomially many queries to the map. One evaluation of $T$ at a point
of $Q$ costs at most $nd+1$ queries to $f$: by Lemma~\ref{lem:level}, query the level
sets $L_{\ge t}(z(a))$ at the distinct positive values $t$ among the $z_{ik}(a)$ and at
$t=1$, and take for each row its largest successful threshold, or $0$. Ask their
algorithm for a point whose residual $\|T(a)-a\|_\infty$ is at most $\gamma/8$; by the
contraction property such a point is within $1/8$ of $x^*$, so by
Lemma~\ref{lem:sep} thresholding at $1/2$ gives $W$. With the bound of the second
version of their paper~\cite[Theorem~1]{CLY24}, linear in the dimension, this uses
$O(n(nd+1)(1+d\log(8n)))$ queries to $f$, which is $O(n^2d^2\log n)$ for $n\ge2$ and
$d\ge1$; again the work between queries is exponential. OpenAI's
preprint~\cite{OpenAI26LP} gives a polynomial-time algorithm for the contraction
problem, and Fearnley~\cite{Fearnley26} gives an exposition. His Theorem~3.9 states
that the max-norm hidden vector problem on a $k$-dimensional grid of width $N$ ``can be
solved using $O(k^{60}\cdot\log(kN))$ queries to $f$ and $O((k+\log N)^{1295})$ bit
operations''. There $f$ is an oracle that, at a grid point, answers a sign in each
coordinate. The signs are required to point towards an unknown hidden grid point with
even coordinates in every coordinate where the distance to it is largest, with $+$ at
the hidden point itself. Raw directions of $T$ do not always meet this promise: for
$n=1$, $d=0$ and $f()=0$, the nearest even grid point has a negative raw direction where
the promise requires $+$. Fearnley's Section~4 handles this by testing each query point
for acceptance first. His Section~4 assumes the map is given by a circuit, which a
hidden $f$ does not provide, so below we apply the black-box Theorem~3.9 directly, with
that acceptance test.

\begin{corollary}[conditional]\label{cor:fearnley}
  If Fearnley's Theorem~3.9~\cite{Fearnley26} holds as stated, then
  $\theta_dx_d\ldots\theta_1x_1.\,f$ can be computed for every monotone $f$ with a
  number of queries and a number of bit operations between queries that are both
  polynomial in $n$ and $d$.
\end{corollary}

\begin{proof}[Proof sketch]
Put $D=(8n)^d$, $\gamma=1/D$, $\lambda=1-\gamma$ and $\epsilon=\gamma/8$. Take
$k=\lceil\log_2(128D^2)\rceil$, so $k=O(1+d\log(8n))$, mesh $\delta=2^{-k}$ and grid
width $N=2^k+1$. Translate a grid point $u\in[N]^n$ to $a=(u-\mathbf 1)\delta\in Q$.

\emph{Oracle.} Compute $y=T(a)$ exactly with at most $nd+1$ queries; all values involved
are rationals with denominator $2^kD$. If $\|y-a\|_\infty\le\epsilon/2$, accept $a$ and
stop. Otherwise answer $+$ in coordinate $i$ if $y_i\ge a_i$ and $-$ otherwise.

\emph{Promise.} Write $t(u)=(u-\mathbf 1)\delta$. Let $h\in[N]^n$ be a grid point with
even coordinates that minimises $\|t(h)-x^*\|_\infty$, and put $h'=t(h)$. Then $h'$ is
within $\delta$ of $x^*$, so $\|T(h')-h'\|_\infty\le2\delta$ and $h'$ is accepted. At a rejected point $a$ put $r=\|a-h'\|_\infty$ and $s=\|y-h'\|_\infty$; then
$s\le\lambda r+2\delta$. If $s\ge r$, both are at most $2\delta/\gamma$, so
$\|y-a\|_\infty\le4\delta/\gamma\le\epsilon/4$, contradicting rejection. So $s<r$,
which forces the required sign in every coordinate where $|a_i-h'_i|=r$. Complete the
oracle, conceptually, at accepted grid points $u$ with valid signs for $h$, for instance
$+$ in coordinate $i$ if and only if $u_i\le h_i$. Until it stops at an accepted point,
the solver sees the same answers as on that completed oracle, so if it never stops early
it returns $h$, whose translation $h'$ is accepted. Either way it ends at an accepted
point $a$, and then $\|a-x^*\|_\infty\le\epsilon/(2\gamma)=1/16$. Thresholding at $1/2$
gives $W$ by Lemma~\ref{lem:sep}.

\emph{Cost.} With $L=n^{60}(k+\log_2 n)$ the solver asks $O(L)$ oracle questions, each
costing at most $nd+1$ queries to $f$, so $O((nd+1)L)$ queries in all. The local work,
including the exact arithmetic and writing the query tuples, is
$O((n+k)^{1295}+L(n+k)^8)$ bit operations. Both are polynomial in $n$ and $d$.
\end{proof}

We stress the condition. Fearnley's manuscript is not refereed, and by its own
statement the proofs in its appendix were written by an AI model. We have not checked
its proof of Theorem~3.9, and the exponents $60$ and $1295$ make the bound only of
theoretical interest. Corollary~\ref{cor:fearnley} is not formalised in Lean, and
Theorem~\ref{thm:poly} does not depend on it. Its algorithm is also a different one: it
does not achieve the query bound of Theorem~\ref{thm:poly}. Fijalkow's Lean
proof~\cite{Fijalkow26} is about games and does not cover arbitrary monotone $f$, so it
does not imply Corollary~\ref{cor:fearnley}.

%% file: sections/instances.tex
\section{The hard expressions}\label{sec:instances}

This section describes the expressions $\FT$ and their duals $\FTd$ that ANP use to
prove the necessity of universal trees for their schemes. We first give the definition,
then the intuition for why they are hard for ANP's class, and finally a reformulation in which every
set that occurs is described by one number (the \emph{chain form}). The chain form is what
makes the analysis of Section~\ref{sec:main} possible. Throughout we use a running example.

\paragraph{Definition.}
Fix an equitable tree $T$ of height $h\ge1$ and width exactly $n$. Number its leaves
$1,\dots,n$ from left to right, and identify leaf $i$ with the $i$-th element of the
$n$-element set, so that subsets of leaves are elements of $\B^n$. Levels of $T$ are
counted from the leaves: the leaves are at level $0$ and the root at level $h$. Each node $v$
covers an interval of leaves $[i,j]$; put
\begin{align*}
  A(v)&=\{1,\dots,i-1\} && \text{(the leaves left of $v$)},\\
  B(v)&=\{1,\dots,j\}   && \text{(the leaves up to the end of $v$)}.
\end{align*}
For a level $\ell$ and $x\in\B^n$, let $v$ be the rightmost level-$\ell$ node with $A(v)\le x$,
and define
\[
  g^+_\ell(x)=B(v), \qquad g^-_\ell(x)=\begin{cases}1&\text{if }x=1,\\A(v)&\text{otherwise.}\end{cases}
\]
Let $f_0()=1$ and
\[
  f_\ell(x_1,\dots,x_{2\ell})=f_{\ell-1}(x_1,\dots,x_{2\ell-2})\wedge g^-_{\ell-1}(x_{2\ell-1})\wedge
  g^+_{\ell-1}(x_{2\ell}).
\]
The hard expression is $\FT=(\langle\mu,\nu\rangle^h,f_h,(0,1))$: it has $d=2h$ fixpoints, and the prefix alternates
$\mu,\nu$, starting with $\mu$ outermost. Each variable pair $(x_{2\ell-1},x_{2\ell})$ is read
through level $\ell-1$ of $T$, so the innermost pair sees the leaves and the outermost pair
sees the coarsest partition. By~\cite[Lemma~5.2]{ANP21} its value is $1$.

The \emph{dual} $\FTd$ swaps every $\mu$ with $\nu$ and replaces $f_h$ by
$\tilde f_h(x)=\neg f_h(\neg x)$, where $\neg$ is complement, applied coordinatewise. Duality
turns least fixpoints into greatest ones, so the value of $\FTd$ is $\neg\|\FT\|=0$. Like
$\FT$, the dual has bounds $(0,1)$, so $\FTd=(\langle\nu,\mu\rangle^h,\tilde f_h,(0,1))$, and
the bounds have no effect on its value.

\paragraph{The running example.}
Let $T=\langle\langle\langle\rangle,\langle\rangle\rangle,\langle\langle\rangle\rangle\rangle$, of height
$h=2$ and width $n=3$ (Figure~\ref{fig:trees}). Its level-$1$ nodes cover the leaf intervals
$[1,2]$ and $[3,3]$, and its root covers $[1,3]$. For level $1$, $g^+_1(x)=\{1,2,3\}$ if
$x\supseteq\{1,2\}$ and $\{1,2\}$ otherwise; that is, $g^+_1$ rounds $x$ \emph{up} to the end of
the level-$1$ block it has reached. At level $0$ the blocks are single leaves, and
$g^+_0$ adds one more leaf to the prefix of $x$.

\paragraph{Why it is hard for fixed trees (intuition).}
On $\FT$ the values can only grow block by block: each step of an iteration at level $\ell$
extends the current prefix to the end of the next level-$\ell$ block, and the blocks are
reached in the order in which $T$ lists them. To reach the full set, the iterations must walk
through the children of every node of $T$ in turn. In ANP's symmetric scheme, trees $U$
and $V$ control the $\mu$- and $\nu$-iterations, respectively. Correctness on $\FT$
forces $T$ to embed in $U$ provided ANP's auxiliary tree $C_T$ embeds in $V$.
On $\FTd$ the $\nu$-iterations make the walk, so correctness forces $T$ to embed in
$V$ provided $C_T$ embeds in $U$~\cite[Cor.~5.4]{ANP21}.
The asymmetric scheme amounts to taking $U=C_{n,h}$. The auxiliary tree $C_T$ has
width at most $n$, so it embeds in $C_{n,h}$~\cite[Lemma~3.4 and proof of Theorem~5.1]{ANP21}.
Thus correctness on all the duals requires $V$ to be universal. In our experiments,
evaluation along the complete tree of branching one less than $T$'s maximum branching,
into which $T$ does not embed, was wrong in every completed trial
(Section~\ref{sec:experiments}).

The tabled algorithm is not told how long the walk is. It simply keeps iterating until the
value stops changing. The question is whether doing so makes it pay for the walk many
times over in the nested iterations. Theorem~\ref{thm:main} shows that it does not.

\paragraph{The chain form.}
For a level $L$ of $T$, let $\Bd_L$ be the set of block boundaries at level $L$: $0$
together with the right end of every level-$L$ leaf interval. These sets are nested, since a
coarser partition has fewer boundaries:
$\{0,n\}=\Bd_h\subseteq\Bd_{h-1}\subseteq\dots\subseteq\Bd_0=\{0,\dots,n\}$. In the running
example, $\Bd_0=\{0,1,2,3\}$, $\Bd_1=\{0,2,3\}$ and $\Bd_2=\{0,3\}$. Conversely, any nested
family of boundary sets of this form determines an equitable tree, so instances and nested
boundary sets are the same thing. Define the rounding functions
\[
  \flo_L(t)=\max\{b\in\Bd_L: b\le t\}, \qquad \cei_L(t)=\min\{b\in\Bd_L: b>t\}
\]
for $0\le t\le n$, with $\cei_L(n)=n$. In the example, $\flo_1$ maps $0,1,2,3$ to $0,0,2,3$
and $\cei_1$ maps them to $2,2,3,3$. Identify the prefix $\{1,\dots,t\}$ with the integer $t$.

\begin{proposition}[chain form]\label{prop:chain}
  On prefixes,
  \begin{gather*}
    g^-_L(t)=\flo_L(t),\qquad g^+_L(t)=\cei_L(t),\\
    f_h(t_1,\dots,t_{2h})=\min_{\ell=1}^{h}\,\min\bigl(\flo_{\ell-1}(t_{2\ell-1}),\ \cei_{\ell-1}(t_{2\ell})\bigr).
  \end{gather*}
  Every value occurring in a run of \BCJLM{}+warm on $\FTd$ is a \emph{suffix}
  $\{t+1,\dots,n\}$, i.e.\ the complement of a prefix.
\end{proposition}

\begin{proof}
  The level-$L$ nodes partition $\{1..n\}$ into intervals; their left ends $\ell$ give the
  sets $A(v)=\{1..\ell-1\}$, and $A(v)\le\{1..t\}$ iff $\ell-1\le t$. The rightmost such
  node is the one whose interval contains $t+1$ (for $t<n$). Its $B(v)$ is the next
  boundary above $t$, and its $A(v)$ is the last boundary at or below $t$. Intersections of
  prefixes are prefixes, which gives $f_h$.

  For the second claim: $\tilde f_h(x)=\neg f_h(\neg x)$, and $f_h$ maps prefixes to
  prefixes, so $\tilde f_h$ maps suffixes to suffixes (the complement of a prefix
  $\{1..t\}$ is the suffix $\{t+1..n\}$). The evaluator
  starts from the full set and from empty tables, and only takes intersections of such values
  and outputs of $\tilde f_h$. The claim follows by induction on the run. Lean proves
  the prefix identities and their dual directly and uses the suffix encoding to
  relate the values, tables and query counts of corresponding calls
  (Section~\ref{sec:lean}).
\end{proof}

So an instance is just $h$ nested partitions of $\{1,\dots,n\}$ into intervals, and every set
in the run is described by a number $t\in\{0,\dots,n\}$. Each pair of fixpoint variables
rounds one of its arguments down to its level's boundaries and the other one up past them.
Writing a suffix by the length $t$ of the complementary prefix reverses the order. In these
coordinates the $\nu$-iterations of the run \emph{climb} through boundaries and the
$\mu$-iterations \emph{fall}, which is the picture used in the next section.

%% file: sections/theorem.tex
\section{Tabled evaluation of ANP's duals}\label{sec:main}

This section states and proves our second result: on ANP's dual expressions, the tabled
algorithm with warm start needs only polynomially many queries. We first state the theorem
and its consequence, the separation from ANP's class. Section~\ref{sec:roadmap} then
outlines the proof.

\begin{theorem}\label{thm:main}
  Let $T$ be an equitable tree of height $h\ge1$ and width $n\ge2$, whose $n$ leaves are the
  states of $\B^n$. \BCJLM{}+warm evaluates
  $\FTd$ correctly with at most
  \[
    h(h+1)\,n-h^2
  \]
  queries. Equality holds if and only if $T$ is a \emph{broom}, that is, the root has
  $n$ children and every other internal node has one.
\end{theorem}

\begin{corollary}\label{cor:separation}
  There are expressions of alternation depth $d=2h$ over $\B^n$ on which every
  fixed-tree evaluator of ANP's asymmetric scheme that is correct on all expressions
  and queries every leaf of its prescribed tree $V$ makes at least
  $\binom{\lfloor\lg n\rfloor+h-1}{\lfloor\lg n\rfloor}$ queries
  (Theorem~\ref{thm:anp},~\cite{CDFJLP19}). Yet \BCJLM{}+warm evaluates them with
  $O(nh^2)$ queries. It is correct on arbitrary expressions if we first absorb
  the input bounds into the oracle $f'=A\vee(B\wedge f)$ and start
  Algorithm~\ref{alg:ev} on the complete tree with upper bound $1$.
  Each query to $f'$ costs one query to $f$.
\end{corollary}

On the running example ($n=3$, $h=2$) the bound is $h(h+1)n-h^2=14$. \BCJLM{}+warm uses
$12$ queries; on the broom of Figure~\ref{fig:trees} it uses exactly $14$. For comparison,
naive nested iteration uses $24$ and $32$ queries on these two trees, and the gap widens
quickly. On the broom with $n=16$ and $h=6$, naive iteration needs $10{,}874{,}816$ queries,
tabling without the warm start $1{,}146{,}614$, and \BCJLM{}+warm exactly the bound, $636$
(Section~\ref{sec:experiments}). (The naive counts stop each iteration at its first
repetition with no cap on $\nu$-iterations; the tabled control caps them at $n$ steps.)

\subsection{Key idea}\label{sec:keyidea}

Take the broom with $n=3$ and $h=2$ (Figure~\ref{fig:trees}). Its prefix is
$\langle\nu,\mu,\nu,\mu\rangle$: an outer $\nu$-loop, and inside each of its steps a
$\mu$-level, an inner $\nu$-loop and another $\mu$-level.

Naive evaluation restarts everything inside each outer step. Each outer step pays for a
complete inner computation, which itself repeats its own inner computation, and so on. That
gives $32$ queries here, and $10{,}874{,}816$ for the broom with $n=16$, $h=6$.

\BCJLM{}+warm does two things differently.
\begin{itemize}
\item \emph{Warm start.} Each $\nu$-loop starts from the value passed down from above
  instead of from the full set, so it only has to climb the remaining distance.
\item \emph{Tables.} Each $\mu$-level remembers its last value and restarts from it.
\end{itemize}
On ANP's instances the two fit together exactly. Whenever the same $\mu$-key is
revisited, its effective cap and bound are unchanged, even though the enclosing
environment may differ. The remembered value is already the answer, and confirming
it takes a single evaluation of the body (one query
at the innermost level). On the broom with $n=3$, the
outer loop takes three steps, the inner $\nu$-loop is entered five times, and four
of the $\mu$-visits reuse a stored value. The total is $14$ queries, which is the bound
$h(h+1)n-h^2$. Without the warm start the count rises to $20$ (and to $1{,}146{,}614$ for
$n=16$, $h=6$). Even without the warm start, every reused value in our runs was
already the answer.\footnote{Checked on all $154$ equitable trees with $2\le n\le5$
and $1\le h\le3$ (\texttt{universal-trees/warm\_vs\_cold\_reuse.py}).}
Warm starts shorten the climbs of the $\nu$-loops, often reducing the number
of distinct query paths (here from $8$ to $6$). They can also save confirmations
on first visits to keys along paths shared by both runs. On the broom with $n=2$
and $h=2$, both runs visit the same four paths, yet the warm run uses $8$ queries
and the cold run $9$.

How often, then, do we pay for a given query path? Each $\mu$-visit along the path
evaluates its body once, with a possible second evaluation only on the first visit
to its key. So each edge of the path can add just one query to the count at its leaf.

\subsection{Proof roadmap}\label{sec:roadmap}

Section~\ref{sec:chaincoords} uses Proposition~\ref{prop:chain} to describe the
run of Algorithm~\ref{alg:ev} on $\FTd$ in chain coordinates. The main proof
(Section~\ref{sec:counting}) needs only these run rules. We draw the query paths,
count the queries at each leaf and show why only the broom attains the bound.

The lemmas in Section~\ref{sec:local} serve the second proof
(Section~\ref{sec:recursive}) and the discussion of table keys in
Section~\ref{sec:sharing}. The second proof derives the bound from exact cost
recursions for the first and later calls at a path. Both proofs are formalised
in Lean (Section~\ref{sec:lean}).

\subsection{Chain coordinates}\label{sec:chaincoords}
By Proposition~\ref{prop:chain} we may work with integers $t\in\{0..n\}$. Number the
algorithm's levels $m=1..h$ from the outside in, and let $L=L(m)=h-m$ be the level of $T$
used by level $m$. Level $m$ has a $\nu$-variable $s_m$ and a $\mu$-variable $r_m$. The
run consists of $\nu$-calls and $\mu$-visits:
\begin{itemize}
\item A \emph{$\nu_m$-call} $(c,b)$ at path $Q$ starts with $\mathit{cur}=b$. Its $i$-th
  child is a $\mu_m$-visit at key $(m,Q.i)$ with cap $c$ and bound $\mathit{cur}$. The call
  stops at the first child that returns $\mathit{cur}$, or after $n$ children. Otherwise
  $\mathit{cur}$ takes the (strictly larger) returned value.
\item A \emph{$\mu_m$-visit} $(c,b)$ at key $K$ starts at
  $x_0=\max(\mathrm{table}[K],b)$, where an absent ("fresh") entry counts as $n$. It
  repeats $x:=\mathrm{body}(x)$ until stable, stores $x$ and returns it. The body is
  \begin{itemize}
  \item the $\nu_{m+1}$-call at path $K$ with cap $\min(c,\flo_L(x),\cei_L(b))$ and bound
    $b$, if $m<h$;
  \item the query $\max(b,\min(c,\flo_0(x),\cei_0(b)))$, if $m=h$.
  \end{itemize}
\item The run is a single $\nu_1$-call with $c=n$, $b=0$.
\end{itemize}
The cap of a level-$m$ call is thus
$\min_{j<m}\min(\flo_{L(j)}(r_j),\cei_{L(j)}(s_j))$.

\subsection{Local structure}\label{sec:local}
The main proof in Section~\ref{sec:counting} needs only Section~\ref{sec:chaincoords}.
The lemmas below track calls at a path for the recursive proof in
Section~\ref{sec:recursive}. Section~\ref{sec:sharing} also uses
Lemma~\ref{lem:fixed} on fixed arguments.

\begin{lemma}[caps are boundaries]\label{lem:caps}
  The cap of every level-$m$ call and visit lies in $\Bd_{L(m)+1}\subseteq\Bd_{L(m)}$.
\end{lemma}
\begin{proof}
  It is $n$ or a minimum of elements of the sets $\Bd_{L(j)}$, $j<m$, all of which are
  contained in $\Bd_{L(m)+1}$.
\end{proof}

Write $\gamma=\cei_L(b)$, $\Emu(c,b)=\gamma$ if $c\ge\gamma$ and $\Emu(c,b)=b$ otherwise,
and $\Enu(c,b)=\max(b,\flo_L(c))$.

\begin{lemma}[values and steps]\label{lem:values}
  \leavevmode 
  \begin{enumerate}[label=(\alph*)]
  \item A $\mu_m$-visit $(c,b)$ starting at $n$ or $\Emu(c,b)$ passes cap
    $\min(c,\gamma)$ to its first body evaluation. If each inner $\nu$-call returns its $\Enu$,
    the visit returns $\Emu(c,b)$ after at most one strict step, with the same
    cap on any repeat.
  \item A $\nu_m$-call $(c,b)$ whose children return $\Emu$ makes one strict step
    to each boundary in $\Bd_L\cap(b,c]$, in increasing order. There may be no
    strict steps. The call reaches $\Enu(c,b)$ and confirms if a child remains.
  \end{enumerate}
\end{lemma}
\begin{proof}
  For (a), the cap at $x$ is $\min(c,\flo_L(x),\gamma)$. Under the hypothesis
  on inner returns, with $\Bd_{-1}=\{0,\dots,n\}$ and $\flo_{-1}=\mathrm{id}$
  for the query,
  \[
    \mathrm{body}(x)=\max\bigl(b,\ \flo_{L-1}(\min(c,\flo_L(x),\gamma))\bigr).
  \]
  \begin{itemize}
  \item If $c\ge\gamma$: for every $x\ge\gamma$, the cap is $\gamma$ and
    $\mathrm{body}(x)=\gamma$, since $\gamma\in\Bd_L\subseteq\Bd_{L-1}$.
  \item If $c<\gamma$: Lemma~\ref{lem:caps} gives $c\le\flo_L(b)\le\flo_L(x)$ for all
    $x\ge b$. So the cap is $c$ and $\mathrm{body}(x)=b$.
  \end{itemize}
  Part (b) follows because a child at $\mathit{cur}$ returns $\cei_L(\mathit{cur})$ while
  this is at most $c$, and returns $\mathit{cur}$ otherwise.
  There are at most $n-b$ boundaries in $\Bd_L\cap(b,c]$, so $n$ children suffice
  to reach $\Enu(c,b)$.
\end{proof}

\begin{lemma}[fixed arguments]\label{lem:fixed}
  All $\nu_m$-calls at a given path have the same arguments $(c,b)$, and so do all
  $\mu_m$-visits of a given key. A non-fresh visit starts at its stored value
  $\Emu(c,b)$ and confirms it in one body evaluation. A fresh visit makes exactly
  one strict step if $\Emu(c,b)<n$ and otherwise confirms immediately.
  In particular every value returned in the run is exact.
\end{lemma}
\begin{proof}
  We prove fixed arguments, valid starts and exact returns together by induction
  over entries and returns in chronological order. The root call is unique.
  \begin{itemize}
  \item On entry to child $i$, the parent call has fixed arguments and its first
    $i-1$ children have returned their $\Emu$. Thus the climb so far fixes the
    child's cap $c$ and bound $b$. A fresh visit starts at $n$. Otherwise the
    last visit stored $\Emu(c,b)\ge b$, so the visit starts there.
  \item At either start the body receives cap $\min(c,\gamma)$ and bound $b$
    by Lemma~\ref{lem:values}(a). Its return is exact by the query rule or,
    when the inner call returns, by induction. Thus the new iterate is
    $\Emu(c,b)$, so any repeat passes the same arguments and confirms.
  \item The visit therefore stores and returns $\Emu(c,b)$, stepping strictly
    just when fresh with $\Emu(c,b)<n$. On return from a $\nu$-call all its
    children have returned exact values, so Lemma~\ref{lem:values}(b) gives $\Enu$.
  \end{itemize}
\end{proof}

\subsection{Drawing the query paths}\label{sec:counting}

Draw an extra path wherever a $\nu$-loop has room to confirm. The leaves
then give the distinct query paths.

\begin{proof}[Proof of Theorem~\ref{thm:main}]
  Label each node of $T$ by its leaf interval $(b,c]$. At each original internal
  node with fewer than $n$ children, append a last child and extend it by a unary
  chain to depth $h$. Label the extension $(c,c]$. Each edge has its own
  table key, the path to its child.

  Under the rules of Section~\ref{sec:chaincoords}, a call at $(b,c]$ with
  bound $b$ and cap $c$ visits each drawn child once in order and returns $c$.
  Induct on remaining height, assuming and preserving the invariant that
  every key below the call is absent or stores its child's right endpoint.
  At depth $h$ the query returns $\max(b,c)=c$.

  In a $\nu_m$-call let $L=h-m$ and $(s,t]$ be the next child.
  The current value is $s$, initially $b$. For an original child, $s,t$ are
  consecutive level-$L$ boundaries. On extensions $s=t=c$, a boundary by
  nesting. Thus $t=\min(c,\cei_L(s))$. The $\mu_m$-visit starts at $x=n$
  if fresh and at $x=t$ otherwise, since $t\ge s$. In either case the body
  has bound $s$ and cap
  \[
    \min(c,\flo_L(x),\cei_L(s))=t
  \]
  since $t$ is a boundary. By induction the body returns $t$ and preserves
  the invariant below the child. It repeats at $x=t$ with the same result
  exactly when the visit is fresh and $t<n$. The visit stores and returns
  $t$, leaving sibling keys untouched. Each original child advances
  the loop from $s$ to $t$. At $c$ the added child confirms or all $n$
  children are used.
  Starting with an empty table at $(0,n]$, the root returns $n$, the empty
  suffix, as required by Section~\ref{sec:instances}.

  Only first visits are fresh, so each child gets one body evaluation per
  parent call, plus one in total if $t<n$. Starting from one root call gives
  each leaf exactly one query plus one per edge on its path with $t<n$.

  Charge each original leaf's queries to itself and each added leaf's to the
  node of $T$ supplying its chain. Each node supplies at most one leaf.
  On the rightmost branch each node pays at most one since every interval
  along its path, including any extension, ends at $n$. At each depth the nodes
  of $T$ partition the $n$ leaves, so at most $n-1$ other nodes pay up to
  $h+1$ each. Nonroot charges total at most
  \[
    h\bigl(1+(n-1)(h+1)\bigr)=h(h+1)n-h^2.
  \]
  With fewer than $n$ children the root pays one but saves at least $h+1$
  at depth one, giving strict inequality. Otherwise each child covers one
  leaf, so $T$ is a broom. The root pays nothing and every nonroot node
  supplies a leaf since $n\ge2$. Off the rightmost branch all $h$ edges
  contribute, giving equality.
\end{proof}

\subsection{A second proof by recursion}\label{sec:recursive}
We now prove the query bound again using exact cost recursions.
The first call finds
no entries below its path and fills in just the entries it needs. By
Lemma~\ref{lem:fixed}, the next call makes the same climb and finds the exact
answer at each key it visits. No sibling can disturb these entries, since the
keys below distinct children $Q.i$ and $Q.j$ have different path prefixes.
Thus we need only two costs, one for the first call at a path (\emph{fresh})
and one for every later call (\emph{warm}).

Work in chain coordinates (Proposition~\ref{prop:chain}). Write $d=h-m+1$ for the
number of pairs of binders left, and put $B_d=\Bd_{d-1}$ for $d>0$.
Depth zero is a query. Let $W_d(c,b)$ and $F_d(c,b)$ be the warm and
fresh costs of a $\nu$-call with cap $c$ and bound $b$. For $d>0$, sum over the
values $v$ at which the call visits a child, starting with $v=b$. At $v$ the
child returns $u_v=\Emu(c,v)$ and passes cap $a_v=\min(c,\cei_{d-1}(v))$ and
bound $v$ to its body
(Lemmas~\ref{lem:caps} and~\ref{lem:values}). Continue from $u_v$ unless $u_v=v$
or all $n$ children have been used. This rule defines the sums for all $b,c\in\{0..n\}$,
and they are the costs of actual calls whenever $c\in B_d$. Every call of the run
satisfies this, since by Lemma~\ref{lem:caps} its cap lies in
$\Bd_{d}\subseteq\Bd_{d-1}=B_d$.

A warm visit confirms its entry by \emph{one body evaluation}. At $d=1$ this is
a query. At $d>1$ it is a whole inner call, itself warm since the previous visit
evaluated the body at the same path. A fresh visit starts at $n$ and evaluates
its body for the first time. If $u_v<n$, it evaluates the body once more to
confirm $u_v$. The path, cap and bound are unchanged, so this second call is warm.
Thus $W_0=F_0=1$ and, writing $[P]$ for the indicator of $P$,
\begin{align*}
  W_d(c,b)&=\sum_v W_{d-1}(a_v,v),\\
  F_d(c,b)&=\sum_v\bigl(F_{d-1}(a_v,v)+[u_v<n]\,W_{d-1}(a_v,v)\bigr).
\end{align*}
The root starts with an empty table and climbs from $0$ to $n$
(Lemma~\ref{lem:values}). Its query count is therefore exactly $F_h(n,0)$.

\paragraph{Below the top.}
Put $C_d(b,c)=\sum_{e=1}^d |B_e\cap(b,c]|$. We claim that
\begin{align*}
  W_d(c,b)&=1+C_d(b,c) &&(b\le c<n),\\
  F_d(c,b)&=(d+1)W_d(c,b) &&(b,c<n).
\end{align*}
Both identities hold at depth zero. Suppose they hold at depth $d-1$.
For the first, the climb takes one step to each boundary in $B_d\cap(b,c]$.
There are at most $c-b<n$ such steps, so there is room for a confirming child.
Each step from $v$ to $a_v$ costs $1+C_{d-1}(v,a_v)$ by induction. The $1$
counts the unique $B_d$-boundary in $(v,a_v]$. The confirming child passes cap
$c$ and costs $1+C_{d-1}(v,c)$. Its interval $(v,c]$ contains no $B_d$-boundary.
These intervals partition $(b,c]$, so the sum counts every boundary once at each
level where it occurs, plus $1$ for the confirmation.

For the second identity, even if $b>c$, every $v$, $a_v$ and $u_v$ is below $n$,
since each return is either $v$ or a boundary at most $c$. By induction each fresh
summand is $d\,W_{d-1}(a_v,v)+W_{d-1}(a_v,v)$. Summing proves the claim.

\paragraph{At the top.}
Write $G_d(b)=F_d(n,b)$. First, $G_d(n)=1$ at every depth. Indeed, at positive
depth the first child returns $n$ on its first body evaluation and the call stops,
so $G_d(n)=G_{d-1}(n)=\cdots=G_0(n)=1$.

For $b<n$ count only boundaries strictly below $n$, putting
$S_d(b)=\sum_{e=1}^d |B_e\cap(b,n)|$. We prove by induction on $d$ that
$G_d(b)\le(d+1)S_d(b)+d+1$. At depth zero both sides are $1$. For $d\ge1$
we prove the sharper estimate
\[
  G_d(b)\le(d+1)S_d(b)+d+[r<n],\qquad r=|B_d\cap(b,n]|.
\]

There are $r$ steps. Let $p$ be the value just before the step to $n$
(so $p=b$ if $r=1$). Each earlier step from $v$ to $\gamma=\cei_{d-1}(v)<n$
costs, by the two identities above,
\[
  F_{d-1}(\gamma,v)+W_{d-1}(\gamma,v)
  =(d+1)\bigl(1+C_{d-1}(v,\gamma)\bigr)=(d+1)C_d(v,\gamma).
\]
Together these steps cost $(d+1)C_d(b,p)$. The step from $p$ to $n$ costs
only $G_{d-1}(p)$, since the $\mu$-visit starts at $n$ and confirms it at once.
But the enclosing $\nu$-call has just \emph{changed} its value. It confirms $n$
if and only if it has a spare child, that is, if $r<n$. This costs $G_{d-1}(n)=1$.

There is no $B_d$-boundary strictly between $p$ and $n$, so
$S_d(b)=C_d(b,p)+S_{d-1}(p)$. Applying the induction hypothesis at $p<n$ gives
\begin{align*}
 G_d(b)&=(d+1)C_d(b,p)+G_{d-1}(p)+[r<n]\\
       &\le(d+1)C_d(b,p)+d\,S_{d-1}(p)+d+[r<n]\\
       &\le(d+1)S_d(b)+d+[r<n],
\end{align*}
which proves the induction step since $[r<n]\le1$.

At the root $S_h(0)\le h(n-1)$. If $r=n$ the indicator vanishes.
If $r<n$, at least one boundary is missing from $B_h$, so $S_h(0)\le h(n-1)-1$,
more than paying for the spare child. In either case
\[
  F_h(n,0)\le(h+1)h(n-1)+h=h(h+1)n-h^2.
\]

In Lean~4 with Mathlib (\texttt{lean/ParityTime/Anp.lean}), \texttt{run\_eq}
gives the root value and exact query count, \texttt{W\_eq} and \texttt{F\_eq}
give the two identities below the top, and \texttt{F\_top\_top},
\texttt{F\_top\_weak} and \texttt{F\_top\_sharp} give the estimates at the top.
\texttt{F\_bound} and \texttt{run\_bound} give the bound for $F_h(n,0)$ and
for the run, respectively.

%% file: sections/lean.tex
\section{The Lean formalisation and its claim}\label{sec:lean}

Theorems~\ref{thm:poly}, \ref{thm:games} and~\ref{thm:main} are machine-checked in
Lean~4 with Mathlib. We first describe the query bounds of Section~\ref{sec:poly}, and
then Theorem~\ref{thm:main}.

\subsection{The query bounds}\label{sec:lean-poly}

The files are in \texttt{lean/ParityTime/PolyQuery} (about $1{,}700$ lines). Apart from
Mathlib, the proofs use no outside results. The main background theorems they take from
Mathlib are Banach's fixed point theorem (\texttt{ContractingWith}), compactness of the
unit cube, and Knaster--Tarski (\texttt{OrderHom.lfp}, \texttt{OrderHom.gfp}), besides
routine facts such as finite well-foundedness and lemmas on ceilings and logarithms. In particular they use neither the
results of Chen, Li and Yannakakis nor any theorem about games.
\begin{quote}\small
\begin{verbatim}
theorem poly_queries (n d : Nat) (hn : 0 < n) (th : Fin d -> Binder) :
  exists t : QTree (Tup n d) (Set (Fin n)) (Set (Fin n)),
    HeightLe t (2 * n * Nat.clog 2 ((n * d + 2) ^ n)) /\
    forall f : MF n d, run f t = nval th f /\
      cost f t <= 2 * n * Nat.clog 2 ((n * d + 2) ^ n)

theorem games_determined (P : Fin d -> Set (Fin n))
    (hP : forall v, exists i, v in P i) :
  exists t : QTree (Tup n d) (Set (Fin n)) (Tup n d -> Set (Fin n)),
    HeightLe t (2 * n + 2) /\
    forall G : Game n, run (G.body P) t = coe (G.body P)
\end{verbatim}
\end{quote}
This is an ASCII rendering: \texttt{th} is $\theta$, \texttt{v in P i} is membership, and
\texttt{coe (G.body P)} is \texttt{G.body P} viewed as a function.
A query algorithm is a tree \texttt{QTree}: a leaf holds the answer, and a node
\texttt{ask q k} sends the argument tuple \texttt{q} to the oracle and continues with
\texttt{k} applied to the reply. \texttt{run f t} follows the path that \texttt{f}
selects, and \texttt{cost f t} counts the nodes on it. \texttt{HeightLe t h} bounds the
number of queries on every path, whatever the replies. The tree is chosen before
\texttt{f}, and it sees \texttt{f} only through the replies. Local computation is free,
because the continuation \texttt{k} is an arbitrary function; the theorem says nothing
about time. \texttt{MF n d} is the type of monotone maps
$(\B^n)^d\to\B^n$, and \texttt{nval} is the nested fixpoint, defined by recursion on $d$
with Mathlib's \texttt{lfp} and \texttt{gfp}, the outermost binder last.
\texttt{nval\_eq\_Em} proves that it agrees with the semantics \texttt{Em} used for
Theorem~\ref{thm:main} below, and \texttt{fuel\_eq} proves that the bound equals
$2n\lceil n\log_2(nd+2)\rceil$. In \texttt{games\_determined}, \texttt{G.body P} is
$x\mapsto\mathrm{CPre}_G(\bigcup_iP_i\wedge x_i)$, with $\mathrm{CPre}_G$ as in
Section~\ref{sec:intro}, and the conclusion is equality of functions, so $f$ is
determined at every argument. \texttt{games\_value} derives the value. Lean needs the
$P_i$ only to cover the states. The Lean map $T$ seeds every maximum with $0$ and every
minimum with $1$, and Lean proves its range, contraction and duality properties on all of
$\mathbb{R}^n$. On the unit cube $Q$ it agrees with the map of
Section~\ref{sec:poly-map}; the fixed point and every point at which the search asks for
signs lie in $Q$, so this agreement is all the correspondence needs. Corollary~\ref{cor:fearnley}
is not formalised.

All these theorems depend only on Lean's three standard axioms, and the files they
depend on contain no \texttt{sorry}, \texttt{native\_decide} or new \texttt{axiom}. A separate audit, by an OpenAI model
run without our context (\texttt{lean/review/poly-queries-fidelity}), checked that the
statements say what Theorems~\ref{thm:poly} and~\ref{thm:games} say. It proved in Lean that
the run and cost of a tree depend only on the replies along its path, that \texttt{MF} is
exactly the monotone maps, and that \texttt{nval} gives the expected values on small
expressions, including one on which exchanging the order of the binders changes the
answer. It found no hypothesis that makes the statements vacuous.

\subsection{Tabled evaluation of the duals}\label{sec:lean-main}

Theorem~\ref{thm:main} is machine-checked in Lean~4 with Mathlib. A machine check only
guarantees that the formal statement follows from the formal definitions. Whether the
formal statement says what the theorem says is a separate question, which a reader must
be able to answer without reading the proofs. This section answers it: we list the
definitions that a reader has to trust, explain how each corresponds to the paper, and
describe the independent checks we made.

\paragraph{The formal statements.}
The Lean files are in \texttt{lean/ParityTime}. In \texttt{Drawn.lean},
\texttt{real\_correct\_drawn} follows the drawn-tree proof of Section~\ref{sec:counting}
without using the cost recursions of Section~\ref{sec:recursive} or any result
derived from them. It has exactly the same statement as \texttt{real\_correct}
in \texttt{AnpExact.lean}, which uses the recursive proof.
\begin{quote}\small
\begin{verbatim}
theorem real_correct (hn : 0 < n) {h : Nat} (hh : 1 <= h)
    (e : Nat -> Finset (Fin n)) :
  (rNu S h h [] (full n) [] rst0).1
      = toN (Em (Sup S h) (duals h) e) /\
  (rNu S h h [] (full n) [] rst0).2.q
      <= h * (h + 1) * n - h ^ 2
\end{verbatim}
\end{quote}
In this ASCII rendering, \texttt{rst0} is the initial state with an empty table
and $q=0$. For every instance \texttt{S} with $n\ge1$ and $h\ge1$, running the evaluator
\texttt{rNu} from the root (empty environment, bound the full set, empty table) returns
the exact value of the expression, and its query counter \texttt{q} ends at most
$h(h+1)n-h^2$. Its proof depends only on Lean's three standard axioms
(\texttt{propext}, \texttt{Classical.choice}, \texttt{Quot.sound}), and the library
contains no \texttt{sorry}. The variable \texttt{e} is the environment of free
variables; the expression has none, so its value does not depend on \texttt{e}.

For $n\ge2$ and $h\ge1$, \texttt{equality\_iff\_broom} in \texttt{Drawn.lean}
proves that the query count equals $h(h+1)n-h^2$ if and only if \texttt{Broom S h}.
This means $B_h=\Bd_{h-1}=\{0,\ldots,n\}$ in the notation of
Section~\ref{sec:recursive}. The root's children are singleton blocks, so by
nesting every partition below the root is the finest one.

\paragraph{What has to be trusted, and how it matches the paper.}
Table~\ref{tab:lean} lists the definitions in \texttt{real\_correct}. The equality
statement adds only \texttt{Broom}, defined above. The proofs use a chain model,
local call invariants and a simulation, none of which enters the statements.

\begin{table}[!tbp]
\centering\small
\begin{tabular}{@{}p{0.2\linewidth}p{0.36\linewidth}>{\raggedright\arraybackslash}p{0.37\linewidth}@{}}
\toprule
Lean name & What it is & Correspondence with the paper \\
\midrule
\texttt{Bds n}, \texttt{S} & nested boundary sets $\mathtt{B}\,d\subseteq\{0..n\}$ with $0,n\in\mathtt{B}\,d$, $\mathtt{B}\,d'\subseteq\mathtt{B}\,d$ for $d\le d'$, and $\mathtt{B}\,0=\{0..n\}$ & each tree $T$ in Section~\ref{sec:instances} gives $\mathtt{B}\,(L+1)=\Bd_L$. Lean also allows instances where $\mathtt{B}\,1$ is not full \\
\texttt{gp}, \texttt{gm}, \texttt{fT}, \texttt{fD} & $g^+$, $g^-$, $f_h$ and $\tilde f_h$, defined on sets (\texttt{Finset}), not on numbers & $B(v)$ and $A(v)$ for the rightmost $v$ with $A(v)\le x$ (except $g^-(1)=1$), the meet over levels and the dual by complement \\
\texttt{fE}, \texttt{Sup} & \texttt{fE} is \texttt{fD} on \texttt{Finset (Fin n)}, reading its arguments from the environment \texttt{e} (variable $x_k$ at position $k$); \texttt{Sup} packages it, as a monotone function, with the complete tree (every node has $n$ children, all universal) & $\tilde f_h$ as the body of $\FTd$; the tree fields are not used by \texttt{Em} \\
\texttt{duals h} & the prefix $\langle\nu,\mu\rangle^h$, outermost first & the prefix of $\FTd$ \\
\texttt{Em} & exact semantics of a prefix: \texttt{lfp} for $\mu$, \texttt{gfp} for $\nu$, from Mathlib's complete-lattice fixpoints & $\|F\|$ without the bounds $(A,B)$, which is $\|F\|$ when $(A,B)=(0,1)$, as for $\FTd$; generic, defined once for every expression and lattice, not for this instance \\
\texttt{rNu} and helpers & the evaluator: $\nu$-loops of at most $n$ children stopping at the first confirming child, $\mu$-visits starting at $\mathrm{table}\wedge B$ (absent $=\emptyset$), and one query $B\wedge\tilde f(\mathit{env})$ per evaluation, which increments \texttt{q}; each $\mu$-iteration has a budget of $n+1$ steps and returns its current value if the budget runs out & Algorithm~\ref{alg:ev} over $C_{n,h}$ on $\FTd$, i.e.\ \BCJLM{}+warm \\
\texttt{toN} & re-indexes a subset of \texttt{Fin n} as a set of naturals & bookkeeping \\
\bottomrule
\end{tabular}
\caption{The definitions a reader must trust to accept \texttt{real\_correct}, with their
meaning. The paper's level $L$ is Lean's \texttt{B (L+1)}. The set-based body and
evaluator occupy fewer than 120 lines in \texttt{AnpReal.lean}.}
\label{tab:lean}
\end{table}

Three design choices keep this list short and the correspondence easy to check.
\begin{itemize}
\item \emph{The exact value is generic.} \texttt{Em} is defined once, by Mathlib's least and
  greatest fixpoints, for every prefix and every monotone function. It knows nothing about
  ANP's instances or about the algorithm. So the theorem says that the algorithm computes
  the true nested fixpoint, not a value defined to agree with it.
\item \emph{The instance is defined on sets.} \texttt{fT} and \texttt{fD} follow ANP's
  definition (the rightmost node whose left complement is below $x$), not our chain form.
  Lean proves the prefix identities of Proposition~\ref{prop:chain}
  (\texttt{gm\_pre}, \texttt{gp\_pre}, \texttt{fT\_pre}) and their dual
  (\texttt{fD\_suf}). A compositional simulation (\texttt{sim}) relates the set
  and chain evaluators. Returned values and resulting tables agree up to the suffix
  encoding, and query counts agree exactly. The fresh and warm call invariants
  capture the local reasoning about repeated visits in Section~\ref{sec:main}.
\item \emph{The query count is part of the evaluator.} Every evaluation of $\tilde f$
  increments the counter \texttt{q}, and nothing else does.
\end{itemize}
Two further details of the statement deserve a word. First, \texttt{Em} has no bounds
$(A,B)$, whereas $\|F\|$ is defined with them (Section~\ref{sec:prelims}). This is harmless
here, because $\FTd$ has bounds $(0,1)$ (Section~\ref{sec:instances}), and with these bounds
$A\vee(B\wedge f)=f$. Second, each $\mu$-iteration of the Lean evaluator stops after at
most $n+1$ steps and then returns its current value. The budget cannot make the theorem
weaker: \texttt{real\_correct} proves that the value returned is exact and the query count
bounded, whatever happens inside. In the runs it covers no $\mu$-iteration reaches the
budget, since each one stabilises within two rounds.

\paragraph{Independent checks.}
We did not rely on reading alone.
\begin{itemize}
\item \emph{Agreement with an independent implementation.} Our specialised Python
  evaluator (\texttt{universal-trees/bcjlm\_levels.py}), written before the Lean
  development, gives the same values and query counts on the instances tested. The file
  \texttt{AnpExamples.lean} contains 485 executable checks (\texttt{\#guard}), generated
  from the Python code. Of these, 300 test \texttt{Real.fD}, 100 test
  \texttt{ExactValue.fE}, and 20 check the values and query counts returned by
  the set-based evaluator \texttt{Real.rNu}. The remaining 65 test the chain model
  and its costs. In particular, the $W,F$ grids compare the Lean and Python
  implementations of the cost recursions. Lean evaluates each check at compile time.
\item \emph{A blind reimplementation.} Working from the paper alone, without access
  to the repository, OpenAI's \texttt{gpt-6.3-astra} independently interpreted the
  definitions and implemented $g^\pm$, $f_h$, the dual, the exact value and
  \BCJLM{}+warm in Python. We compared this implementation with Lean on a much
  larger set of trees than the guards cover. Across all $1{,}794$ equitable trees
  of width $2$ to $6$ and height $1$ to $4$, all
  $62{,}362$ comparisons with the Lean definitions \texttt{gp}, \texttt{gm}, \texttt{fD} and
  \texttt{rNu} agree (\texttt{lean/review/blind-implementation/}).
\item \emph{Agreement with the C++ solver.} On the parity games tested, the C++ solver
  reproduces the Python query counts exactly (Section~\ref{sec:experiments}).
\item \emph{Axioms.} \texttt{\#print axioms real\_correct} lists only the three standard
  axioms. We also checked that the library modules and the files they import contain no
  \texttt{sorry}, \texttt{admit}, \texttt{native\_decide} or new \texttt{axiom}. Two
  review fixtures outside the library, \texttt{lean/review/canary} and
  \texttt{lean/review/human-proof}, contain deliberate placeholders; no theorem depends
  on them.
\end{itemize}

\paragraph{What is not covered.}
We tested Lean's \texttt{rNu}, specialised to $\FTd$ over $C_{n,h}$, against two
Python implementations of these instances. Separately we compared the general Python
and C++ implementations on parity games. Equivalence between implementations is
not formalised. Lean proves Theorem~\ref{thm:main} unconditionally.
For general expressions on a complete lattice with decidable equality,
\texttt{EVu\_value} in \texttt{Exact.lean} assumes a bound on chain length.
The Boolean marking \texttt{univ} must mark the root, and every marked call in
\texttt{Occ} must have table-free value \texttt{Rm} equal to its capped exact value
\texttt{Ec}. From the root, \texttt{Occ} includes every child in the table-free
$\nu$-sequence and every $\mu$-body argument at or below the table-free least
fixpoint. We invoke ANP for the link between tree universality and this hypothesis
(Section~\ref{sec:lazy}).
The lower bounds used in Corollary~\ref{cor:separation}
(Theorem~\ref{thm:anp} and~\cite{CDFJLP19}) are cited, not formalised.

\paragraph{Artifact.}
The Lean development (toolchain \texttt{v4.37.0-rc1}; the Mathlib
version is pinned in \texttt{lake-manifest.json}), the Python and C++
implementations, the experiment scripts and all data of the first version are publicly
available at \url{https://github.com/somesh-jha/universal-tree-hard-instances}. The
formalisation of Section~\ref{sec:lean-poly} and its fidelity audit
(\texttt{lean/ParityTime/PolyQuery}, \texttt{lean/review/poly-queries-fidelity})
accompany this revision and will be released there with it; at the time of writing they
are not yet in that public repository. Everything will be archived with a permanent
identifier (Zenodo) at publication.

%% file: sections/lazy.tex
\section{A lazy universal-tree evaluator}\label{sec:lazy}

Theorem~\ref{thm:main} concerns \BCJLM{}+warm, which is Algorithm~\ref{alg:ev} over the
complete tree. The same algorithm can be run over any tree, in particular over ANP's small
universal trees $S_{n,h}$. This gives a natural hybrid of the two approaches: it follows the
tree like ANP's evaluation, but returns early when a universal child confirms the current
value, and it tables the $\mu$-levels. This section reports what we know about it. It is the
starting point for the experiments on sharing in Sections~\ref{sec:sharing}
and~\ref{sec:experiments}.

\paragraph{Correctness (machine-checked).}
On a complete lattice with decidable equality and a bound on chain length,
\texttt{EVu\_value} in \texttt{Exact.lean} proves that Algorithm~\ref{alg:ev} returns
the exact value under the following hypotheses. The run starts with an empty table
and upper bound $\top$, with the expression's bounds absorbed into the oracle as in
Corollary~\ref{cor:separation}. Lean's \texttt{univ} is a Boolean marking of tree
nodes. The root must be marked, and at every marked call satisfying \texttt{Occ}
the table-free value \texttt{Rm} must equal the capped exact value \texttt{Ec}.
Starting at the root, \texttt{Occ} includes all children of each $\nu$-call in the
table-free sequence and the body of each $\mu$-call at every argument at or below
its table-free least fixpoint, even arguments the iteration never visits.
For $\B^n$ we invoke ANP's Lemma~3.4 to justify exactness when the marked subtrees
are universal. That lemma identifies the table-free value with the exact expression
under a \emph{fixed} upper bound $B$, while inside a $\nu$ the capped value
\texttt{Ec} passes the current argument $y$ down as the cap; one more step identifies
the two. Write $H_B(y)$ for the exact inner expression with the outer variable frozen
at $y$ and cap $B$. By induction on the expression, the $\nu$-body of \texttt{Ec} is
$J(y)=B\cap H_y(y)$. Every fixed point $y$ of $J$ lies below $B$, so
$y\le H_y(y)\le H_B(y)$ by monotonicity in the cap, so $y$ lies below the greatest fixpoint $z$ of $H_B$.
Conversely, $z$ satisfies $H_B(z)=z\le B$, so ANP's Proposition~2.3 lets us
shrink the cap from $B$ to $z$ and gives $H_z(z)=z$; thus $z$ is a fixed point of $J$, and therefore its greatest one.
Leaves and $\mu$-binders agree directly, so \texttt{Ec} equals the exact expression
with fixed cap, and Lemma~3.4 applies.
Without these hypotheses the claim fails: a root with fewer than $n$ children can stop
a $\nu$-loop too early. On the way, the formalisation proves two further facts.
\begin{itemize}
\item \emph{Bounds are harmless} (ANP's Proposition~2.3, \texttt{Ec\_eq\_Em}): if the true
  value lies below the bound $B$, evaluating with the bound gives the true value.
\item \emph{Every tree over-approximates} (\texttt{Ec\_le\_Rm}): along any tree, universal or
  not, the evaluation returns at least the exact value of the correspondingly bounded
  expression. Our first hand proof needed a delicate bookkeeping condition for this; in the
  formal proof it disappears, because the exact side carries the same bounds.
\end{itemize}

\paragraph{Cost (hand proof).}
Consider expressions over $\B^n$ with alternating prefix $\mu(\nu\mu)^h$, including
padding. Let $L_h(V)$ be the number of nodes at depth $h$ in a tree $V$ of height $h$.
Over any such tree the evaluator makes at most $L_h(V)\bigl((h+1)n+1\bigr)$ queries.
More precisely, each table key at $\nu$-depth $m$ is visited at most $1+mn$ times. For
$V=S_{n,h}$ this keeps the quasi-polynomial guarantee of ANP's algorithms, and for $V=C_{n,h}$
it gives $O(hn^{h+1})$, the order of the original tabled algorithm. The proof is written out in
the repository (\texttt{universal-trees/COST\_PROOF.md}). Each of its steps was also checked
on random instances, and the two facts it takes from the correctness proof are
machine-checked; the counting itself is not yet formalised.

\paragraph{The footprint.}
For the same alternating prefix $\mu(\nu\mu)^h$ over $\B^n$, the cost bound has a
useful converse. Call the \emph{footprint} $\mathcal{F}$ of a run the
number of distinct innermost contexts, i.e.\ full table paths at which a query is made,
counted as paths even if an evaluator merges table entries. Then
\[
  \mathcal{F}\;\le\;\text{queries}\;\le\;\mathcal{F}\cdot\bigl((h+1)n+1\bigr)
\]
for any evaluator of this family in which every visit of a table entry starts at the stored
value and its iterates climb within the visit, stored values only increase, and each
$\nu$-call evaluates each child key at most once. Plain lazy evaluation satisfies all three (the first two are proved in Lean). So such
an evaluator is polynomial \emph{exactly when its footprint is}, and the question
"can tabled evaluation be polynomial?" becomes a question about how many distinct
contexts it visits. This is the measure used in Section~\ref{sec:sharing}.

%% file: sections/sharing.tex
\section{Sources of hardness}\label{sec:sharing}

Theorem~\ref{thm:main} gives a polynomial query bound for \BCJLM{}+warm on ANP's duals.
On parity games we also study how many distinct contexts the evaluator visits.
A natural way to reduce this count, reusing stored results
keyed by position across the skip rule's fallback, is unsound. The data is presented in Section~\ref{sec:experiments}; here we
explain the phenomena.

\subsection{Width and state}

\paragraph{Width.}
ANP's asymmetric worklist algorithm must provide for the widest shape the iterations
could take on any input of size $n$. This is the universal-tree barrier. On ANP's duals
$\FTd$, the lazy evaluator of Section~\ref{sec:lazy} run along the succinct tree, which may
stop early but must evaluate every child before the universal one, still queried at
between $22\%$ and $73\%$ of the depth-$h$ nodes of $S_{n,h}$ on our instances.
\BCJLM{}+warm escapes because its "tree" is the complete tree, which it never builds: it
follows the iterations wherever they go and stops when they stabilise.

\paragraph{State.}
In \BCJLM{}+warm a table key records, for each enclosing $\nu$-loop, how many steps it has
taken. On ANP's duals few distinct situations occur. By Lemma~\ref{lem:fixed},
whenever an entry is reused it has the same effective cap and bound as when it was computed.
On several counter families of parity games, built so that nested iterations behave
like a binary counter, the local growth exponent of the query count for \BCJLM{}+warm
rose over the measured range (Section~\ref{sec:experiments}). The footprint bound of
Section~\ref{sec:lazy} relates queries to the number of distinct innermost contexts
visited. It does not specify how many entries must be kept simultaneously.

\subsection{Sharing stored results}

The obvious remedy for state blow-up is to let different situations share table entries.
Consider the lazy evaluator along the succinct tree, with one change, the \emph{skip} rule.
Our implementations \emph{mark} a child as universal if it is a leaf or a descriptor
$S_{m,r}$ with $m\ge n$; this is sufficient for universality but not equivalent to it on
every tree. When an unmarked child confirms the current value, skip jumps straight to the
next marked child, if a later one exists, and otherwise continues with the next child. If
the children run out and some child is marked, it repeatedly re-evaluates the first marked
child until it confirms (the \emph{fallback}); if no child is marked, it returns the last
value. This is the rule our implementations use. Skip saves work but re-enters children, so the
table key must say which entries may be reused. We studied two keyings.
\begin{itemize}
\item \emph{Position keys}: the key of a $\mu$-entry records only the child positions on the
  path, as in Algorithm~\ref{alg:ev}. The table then has the size of the tree, which is
  quasi-polynomial for $S_{n,h}$, and repeated evaluations of a child share one entry. This is
  the cheap option.
\item \emph{Sequence keys}: the key records, for each enclosing $\nu$-loop, the whole
  sequence of children evaluated so far. Every repetition gets a fresh entry.
\end{itemize}
We conjecture that sequence keys are sound. The intended reason is that an entry is
reused only when the enclosing values can only have grown since it was stored, which is
the condition under which starting a least fixpoint from a stored value is safe. Our hand
proof, which is not formalised, assumes that every exhaustion of the children ends in the
fallback through a marked child. It misses nodes with no marked child, such as the
copies of $S_{7,2}$ inside $S_{15,3}$, where skip can return on exhaustion without an
exact confirmation, possibly after descendants have themselves skipped or fallen back.
So their soundness remains conjectural; we know of no counterexample. But on six of
the hard families their footprint roughly doubled or more with each unit of the size
parameter over short measured ranges (Section~\ref{sec:experiments}).

Position keys keep the footprint small, and on most families their growth looks polynomial
over the sizes we could measure. But combined with skip they are \emph{unsound}: they can
return a set that is not the value of the expression. (Plain lazy evaluation uses the same
keys and is sound; the trouble is reuse after skip's fallback.)

\paragraph{Why position-keyed reuse after skip is unsound.}
A table entry for a $\mu$-level stores the least fixpoint computed under some values of the
enclosing variables. If it is reused after an enclosing $\nu$-value has \emph{decreased}, the
stored set may lie above the new least fixpoint. A $\mu$-iteration started above its least
fixpoint can stop at a larger fixpoint and never come down. With position keys this
happens in the fallback, which re-enters the same child after the enclosing value has
dropped. A short argument shows that, at the outermost level, and assuming the stored value
was itself correct, the reuse is unsafe exactly when the fallback is entered before the
enclosing $\nu$-value has reached its fixpoint, that is,
when every child after the universal one has failed to make the progress that was still
needed. This is a race between the remaining children and the remaining work, and it is a
width effect again. On arbitrary monotone functions it is easy to lose: on ANP's dual with
$T=\langle\langle\langle\rangle,\langle\rangle\rangle^3\rangle$ ($n=6$, $h=2$), position keys return the set
$\{5,6\}$ instead of the value $\emptyset$, and 205 of 4{,}000 small random duals fail.

\paragraph{A parity game on which position keys fail.}
For parity games the question is harder, since $f$ then has the special form of
$\mathrm{CPre}$. All small games are evaluated correctly: every compressed game with exactly
three vertices ($71{,}344$ games) or exactly four vertices ($121{,}500{,}000$), and about
470{,}000 games of up to 14 vertices found by a search aimed at the failure mode. Encoding ANP's duals as games does not help either: the dual's one-step
function turns out to be a disjunction of single input bits, so it is exactly the
$\mathrm{CPre}$-formula of a game. The game copies each (level, bit) pair used in the
disjunctions as a vertex, adding a losing sink if needed. In $14$ trials (two of them
repeats of the same instance), the dual run along the game's wider tree still failed
twice, and so did the dual with an unused innermost $\nu$ added (this keeps all original
levels, so it does not reproduce the game's prefix in every trial). These counts are for
the implemented marking; with an exact structural universality test the wider-tree runs
fail $3$ times out of $14$. Padding the dual to the game's number of states, which also
changes the marking, and the game itself gave no failures. So padding sufficed in these
trials, but the data do not isolate width as the cause. A direct construction does work.

\begin{figure}[t]
  \centering
  \begin{tikzpicture}[>=stealth, every node/.style={font=\scriptsize},
      ev/.style={circle,draw,inner sep=1.2pt,minimum size=7mm}]
    \node[ev] (x) at (0,0) {$x{:}3$};
    \node[ev] (um) at (1.6,0) {$u_m{:}2$};
    \node (dots) at (3.0,0) {$\cdots$};
    \node[ev] (u1) at (4.4,0) {$u_1{:}2$};
    \node[ev] (ex) at (6.2,0) {$\mathit{exit}{:}4$};
    \draw[->] (x) -- (um);
    \draw[->] (um) -- (dots);
    \draw[->] (dots) -- (u1);
    \draw[->] (u1) -- (ex);
    \draw[->,rounded corners] (u1) -- (4.4,0.8) -- (0,0.8) -- (x);
  \end{tikzpicture}
  \caption{The gadget $H(m,\mathit{exit})$. All vertices belong to Even. While $\mathit{exit}$ is in
  the outer $\nu$-value, the gadget is won through it. Once $\mathit{exit}$ is gone, the only
  infinite play repeats priorities $3$ and $2$, so Even loses. Noticing this takes $m+1$
  iterations of the inner (priority-$2$) $\nu$-loop. With fewer, $x$ survives in the result
  and the priority-$3$ $\mu$-iteration re-supports $u_1$, so the gadget looks unchanged.}
  \label{fig:gadget}
\end{figure}
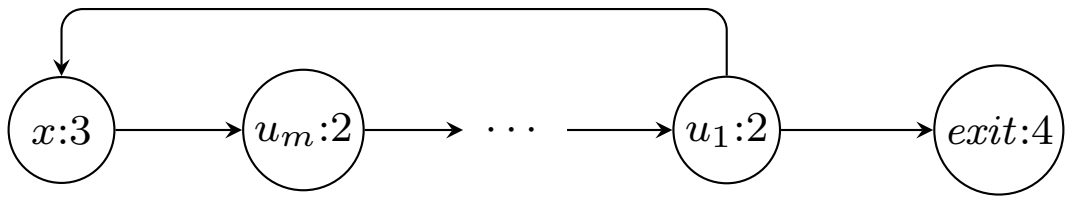

The game is built from the gadget of Figure~\ref{fig:gadget}: a vertex $e$ of priority $4$ whose
only move leads to a priority-$1$ self-loop $s$; a gadget $G_1=H(3,e)$; a priority-$4$ vertex
$e_2$ whose only move leads to the vertex $u_3$ of $G_1$; and a gadget $G_2=H(7,e_2)$. All $15$ vertices belong
to Even, and Even wins from none of them: every play ends in the loop at $s$ or in a cycle
repeating priorities $3$ and $2$. The run of position-keyed skip along $S_{15,3}$ goes as
designed.
\begin{enumerate}
\item The first child at the outermost level removes $e$ and $s$.
\item The second child does too few inner iterations to see that $G_1$ is lost, so it
  returns the current value unchanged, and skip jumps to the universal child. That child
  computes the exact next value, which removes $G_1$ and $e_2$. The outer value has not yet
  reached its fixpoint, since $G_2$ is still in it.
\item Every later child does at most $7$ inner iterations \emph{per invocation}. The
  first invocation with the priority-$3$ $\mu$-argument empty would need $8$ consecutive
  steps to eliminate $x$ in $G_2$; once $x$ survives, the next $\mu$-argument restores
  support, so later invocations (the later $S_{7,2}$ child, for instance, makes $21$
  priority-$2$ steps in three calls of $7$) do not eliminate it either. So none makes
  progress, and the fallback re-enters the universal child.
\item There the $\mu$-level directly below starts from its stored entry, which was computed
  when $G_2$ was still supported. The iteration starts above the new least fixpoint, keeps
  $G_2$, and confirms it.
\end{enumerate}
The algorithm answers that Even wins exactly on $G_2$. Oink~\cite{vD18Oink} (Zielonka's
algorithm, with its solution verifier), Emerson--Lei iteration and our Python reference all
agree that the winning set is empty. The same construction breaks position-keyed skip on every
size from $23$ to $31$ vertices that we tried. Sequence keys, whose soundness is
conjectural, and plain lazy evaluation along $S$ or $C$, which is sound, answer correctly.

\paragraph{What this means.}
Position-keyed reuse across the skip rule's fallback can return a wrong winning region,
even with the structure of $\mathrm{CPre}$. The failure
has a precise shape: a least-fixpoint value is \emph{re-supported} across an inner
greatest-fixpoint iteration that was cut short. Any sound way of sharing stored results
must rule this out, and an algorithm that rules it out cheaply would have to exploit more
structure than positions in an iteration scheme.

%% file: sections/experiments.tex
\section{Experiments}\label{sec:experiments}

This section tests the paper's claims on data. We state three research questions
(Section~\ref{sec:rq}), summarise the answers (Section~\ref{sec:highlights}), describe the
instances, implementations and machines with the reason for each choice
(Section~\ref{sec:setup}), and then give the detailed results in the order of the questions
(Section~\ref{sec:details}). All numbers are query counts unless stated otherwise; the
data and scripts are in the public artifact (Section~\ref{sec:lean}).

\subsection{Research questions}\label{sec:rq}

The experiments were designed to answer three questions.
\begin{description}
\item[RQ1] \emph{Does adaptivity escape the universal-tree barrier in practice?} On ANP's
  dual expressions, how does \BCJLM{}+warm compare with evaluation along a fixed
  universal tree, and how much does each of its two ingredients (tables, warm start)
  contribute? This tests Theorem~\ref{thm:main} beyond its statement: the constants,
  the worst case, and the alternatives.
\item[RQ2] \emph{Where does hardness come from beyond width?} On the standard hard
  families of parity games, how do the evaluators scale, and what stops them?
\item[RQ3] \emph{Can stored results be shared cheaply without losing soundness?} Which
  table keyings are correct, and what do the correct ones cost?
\end{description}

\subsection{Experimental highlights}\label{sec:highlights}

\begin{description}
\item[Answer 1] Yes. On $120$ random instances of ANP's duals ($n\le64$, $h\le8$), \BCJLM{}+warm is
  always correct, always within the bound of Theorem~\ref{thm:main}, and uses between
  $0.56\,nh$ and $6.9\,nh$ queries. Evaluation along the succinct universal tree queries at
  22--73\% of its depth-$h$ nodes: at $n=64$, $h=8$, on the first of the four sampled
  trees, it makes $81{,}069$ queries against $1{,}304$. On the broom with $n=16$, $h=6$, naive iteration needs $10{,}874{,}816$
  queries, tabling alone $1{,}146{,}614$, the warm start alone $5{,}766$, and the two
  together $636$. A search over tree shapes found the broom, the worst case of
  the theorem.
\item[Answer 2] On several counter families the local growth exponent of
  \BCJLM{}+warm rose over the measured range, for example from $3.1$ to $8.5$
  on Jurdzi\'nski's games ($n\le507$). The solvers had different limits on the
  sizes tested, so their largest solved sizes alone do not establish relative
  growth rates. Of $3{,}322$ jobs, $2{,}234$ returned answers, all agreeing with Oink.
  The other jobs timed out ($938$) or exceeded the memory limit ($150$).
\item[Answer 3] Not by position. Sequence keys are conjecturally sound (Section~\ref{sec:sharing}), but on six families their
  footprint roughly doubled or more per size increment over short ranges. Position keys are cheap but
  unsound: they fail on $205$ of $4{,}000$ small black-box instances and on a constructed
  15-vertex parity game. They are correct on all compressed games with exactly three
  or four vertices ($71{,}344$ and $121{,}500{,}000$) and on about $470{,}000$ searched
  games of up to $14$ vertices.
\end{description}

\subsection{Experimental setup}\label{sec:setup}

\paragraph{Instances, and why.}
\begin{itemize}
\item \emph{ANP's duals $\FTd$} (RQ1, RQ3): random equitable trees $T$ with $n\le64$ leaves and
  height $h\le8$, plus the brooms. These are the instances behind the universal-tree lower
  bound, so they are where adaptivity has to prove itself.
\item \emph{The sixteen hard families of parity games} (RQ2, RQ3), from the generators of
  Oink~\cite{vD18Oink} and PGSolver~\cite{FL09}. Each was built to defeat a known algorithm:
  Zielonka's recursive algorithm, strategy improvement, priority promotion, tangle learning,
  or progress measures (Table~\ref{tab:sweep}). They are the established adversarial
  benchmarks; an evaluator that survives them has survived the known worst cases of the
  known methods. Each family has a size parameter $N$; we used $N\le60$ and at most
  $20{,}000$ vertices.
\item \emph{Small and searched games} (RQ3): every game with exactly three or exactly four
  vertices (every
  vertex has a nonempty successor set). Priorities are \emph{compressed}: the occupied
  priorities are sorted, consecutive ones of the same parity are merged, and the result is
  renumbered starting from the parity of the smallest, so $(0,2,2)$ becomes $(0,0,0)$.
  This preserves the winner but can change the number of binders. Priority vectors that
  coincide after compression are counted once ($26$ on three vertices and $150$ on four), and games
  found by hill climbing towards the failure mode of position keys. These probe soundness
  where the families say nothing.
\end{itemize}

\paragraph{Implementations.}
The algorithms are implemented twice: in Python, as a readable reference, and in C++
(\texttt{lazyfix}), for speed. The two produce identical query counts on every instance
compared. The Python code was also the source of the Lean executable checks
(Section~\ref{sec:lean}). The reference solver is Oink~\cite{vD18Oink}, run with its solution
verifier enabled; for small games we also use
Emerson--Lei iteration and our own implementation of Zielonka's algorithm. A run counts as
correct only if its winning region equals the reference's.

\paragraph{Machines and limits.}
The family sweep ran on a shared Linux server (2$\times$ Intel Xeon Silver 4410T, 40
threads, 125\,GB), running 20 to 24 single-threaded jobs at a time: $3{,}322$ jobs (16 families,
solver-dependent ranges of $N$, five solvers). Pass~1 capped every job at 600\,s. Passes~2
and~3 reran, at 3{,}600\,s and 5\,GiB, every crash and the three sizes above each solver's
frontier. The ANP-instance and search experiments ran in Python on a small cloud machine
(2 cores, 7\,GB). Times on the shared server vary by about $\pm30\%$, so we report query
counts, which are exact and machine-independent, and use times only to explain frontiers.

\subsection{Experimental details}\label{sec:details}

\paragraph{RQ1: adaptivity on ANP's instances.}
On $120$ random instances (four trees for each $n\in\{4,8,16,32,64\}$ and each
$h\in\{2,3,4,5,6,8\}$), \BCJLM{}+warm returned the correct value in every case and
never exceeded $h(h+1)n-h^2$. Its query count per $nh$ ranged from $0.56$ to $6.88$. By
contrast, the lazy evaluator along $S_{n,h}$, which also stops early but has to evaluate every
child before the universal one, queried at between $22\%$ and $73\%$ of the depth-$h$ nodes of
$S_{n,h}$. At $n=64$, $h=8$, on the first of the four trees, that is $39{,}501$ of
$141{,}569$ nodes and $81{,}069$ queries, against $1{,}304$ for \BCJLM{}+warm; over the four
trees the ranges are $78{,}846$--$193{,}978$ and $597$--$1{,}411$. ANP's lower bound is visible directly. In a separate sample of $150$ duals we tested
each $T$ against the complete tree of branching $b-1$ and height $h$, where $b$ is the
maximum branching of $T$, so that $T$ does not embed in it. Six trials exhausted the
budget; all $144$ completed trials returned a wrong value. On the
broom with $n=16$, $h=6$, the warm-start control uses the same complete tree and
stopping rule as \BCJLM{}+warm, with tables disabled (\texttt{test\_l4.py}). The two
controls without warm start are BCJLM variants. In both, every iteration stops at the
first repetition. Only the tabled one caps $\nu$-iterations at $n$ steps and reuses stored
$\mu$-values; the naive one has no cap, so a $\nu$-iteration that makes $n$ strict steps
also pays for the confirming step after them.

\begin{center}\small
\begin{tabular}{@{}lr@{}}
\toprule
evaluator & queries \\
\midrule
naive nested Kleene iteration & $10{,}874{,}816$ \\
tabled, without warm start (a variant of~\cite{BCJLM97}) & $1{,}146{,}614$ \\
warm start without tables & $5{,}766$ \\
tabled with warm start (\BCJLM{}+warm) & $636$ \\
bound $h(h+1)n-h^2$ & $636$ \\
\bottomrule
\end{tabular}
\end{center}

Finally, hill climbing over tree shapes for $h\in\{2,\dots,6,8\}$ and $n\in\{8,16,32\}$, to
maximise the query count of \BCJLM{}+warm, converged in every cell to the broom or to a tree
differing from it in one branch. The broom attains the bound exactly, which we checked for
$h\le10$.

\paragraph{RQ2: the hard families.}
Table~\ref{tab:sweep} gives, for each family and solver, the largest $N$ solved, with the number
of vertices. The five solvers are a BCJLM variant without warm start (tabled
$\mu$-levels, each $\nu$-iteration restarted from the full set, both kinds of iteration
stopped at the first repetition), \BCJLM{}+warm
(\texttt{lazy\_C}), and three variants along the succinct tree with the skip rule of
Section~\ref{sec:sharing}: with position keys (\texttt{lazy\_S\_skip}), with sequence keys
(\texttt{lazy\_S\_skip\_seqkey}), and a race between skip and plain lazy evaluation
(\texttt{lazy\_S\_race}). The job list stopped BCJLM at $N=14$ and \BCJLM{}+warm at $N=20$, so
their entries at those values are not limits. Throughout, ``BCJLM'' in the table and
below means this variant; the published algorithm schedules $\nu$-iterations
differently~\cite{BCJLM97}.

\begin{table}[t]
\centering\small
\resizebox{\linewidth}{!}{%
\begin{tabular}{@{}lrrrrr@{}}
\toprule
family (target algorithm) & BCJLM & \BCJLM{}+warm & S, skip & S, seq.\ keys & S, race \\
\midrule
tc (two counters) & 7 (182) & 18 (1062) & 60 (11100) & 60 (11100) & 51 (8058) \\
tc+ (vs.\ tangle learning) & 5 (180) & 14 (3024) & 4 (104) & 4 (104) & 4 (104) \\
counter\_core (divide et impera) & 7 (45) & 16 (99) & 60 (363) & 19 (117) & 52 (315) \\
counter\_rob & 7 (206) & 15 (798) & 48 (7299) & 17 (1006) & 41 (5374) \\
counter\_qpt (QP progress measures) & 14 (28) & 20 (40) & 60 (120) & 60 (120) & 60 (120) \\
counter\_rr (priority promotion) & 14 (56) & 20 (80) & 60 (240) & 42 (168) & 60 (240) \\
counter\_dp (priority promotion) & 14 (60) & 20 (84) & 60 (244) & 59 (240) & 60 (244) \\
counter\_m & 14 (45) & 20 (63) & 60 (183) & 60 (183) & 60 (183) \\
counter\_ortl (tangle learning) & 14 (71) & 20 (101) & 60 (301) & 20 (101) & 60 (301) \\
counter\_symsi (strategy impr.) & 7 (72) & 11 (112) & 45 (452) & 15 (152) & 37 (372) \\
recursiveladder (Zielonka) & 11 (55) & 19 (95) & 60 (300) & 60 (300) & 60 (300) \\
jurdzinski (progress measures) & 12 (432) & 13 (507) & 33 (3267) & 14 (588) & 26 (2028) \\
mcladder & 14 (43) & 20 (61) & 60 (181) & 22 (67) & 60 (181) \\
switchallexp (strategy impr.) & 2 (35) & 4 (63) & 25 (357) & 22 (315) & 21 (301) \\
switchbestexp (strategy impr.) & 1 (35) & 2 (60) & 19 (485) & 14 (360) & 17 (435) \\
friedmannsubexp (strategy impr.) & 2 (44) & 4 (119) & 25 (3080) & 23 (2627) & 20 (2015) \\
\bottomrule
\end{tabular}}
\caption{Largest size parameter $N$ solved, with the number of vertices in parentheses
($N\le60$; 600\,s per run, with reruns at 3{,}600\,s and 5\,GiB at the frontier; some
sizes just above a frontier had only the 600\,s trial). Families are generated by
Oink~\cite{vD18Oink} and PGSolver~\cite{FL09}. All $2{,}234$ completed runs agree with Oink.
The three succinct-tree solvers use the skip rule; the position-keyed ones (skip, race) are
unsound in general, and sequence keys are only conjecturally sound
(Section~\ref{sec:sharing}), so their columns measure heuristics.}
\label{tab:sweep}
\end{table}

Three observations.
\begin{itemize}
\item \emph{Query growth.} We measure growth by local exponents
  \[\log(q_b/q_a)\,/\,\log(n_b/n_a)\]
  of the query count $q$ in the number of vertices $n$, over
  ranges with $n_b\ge1.6\,n_a$, where $n_b$ is the first measured size with that property.
  We use only runs with $q\ge50$, and split counter\_dp, counter\_m, counter\_rr and
  recursiveladder into even and odd $N$, whose counts alternate (\texttt{chtc/growth.py}).
  Failed runs are left out, so a trend describes only the sizes that finished. For \BCJLM{}+warm the exponent rises on several
  counter families, including jurdzinski from $3.1$ to $8.5$ ($n\le507$), tc from $1.8$ to
  $6.6$ ($n\le1062$), counter\_core from $4.5$ to $10.4$ ($n\le99$). The BCJLM variant
  reaches a local exponent of about $14$ on counter\_symsi. On recursiveladder, with even
  and odd $N$ kept apart, the largest exponents for \BCJLM{}+warm are $11.1$ (even $N$)
  and $12.7$ (odd $N$). These ranges differ, so they do not rank the two algorithms. These finite
  ranges do not establish super-polynomial growth.
\item \emph{The succinct-tree variants.} With position keys, the exponent settles over
  the measured ranges: near $2$ on tc ($n\le11{,}100$), counter\_rob, friedmann\-subexp and
  counter\_qpt; near $3$ on jurdzinski and switch\-best\-exp; near $4$ on six counter families.
  Counter\_dp and counter\_m still creep up, with shrinking increments. On
  recursiveladder the three variants solved every even $N$ up to $60$, where the exponent
  of the two standalone skip variants settles near $4$ ($n\le300$; the race's last
  exponents range from $3.2$ to $4.2$), but only the odd sizes up to $N=11$: every odd $N$ from
  $13$ to $59$ failed for all three ($64$ timeouts and $8$ memory failures in $72$ runs).
  For example, position-keyed skip used $17{,}115{,}062$ queries at $N=11$ and $21{,}650$
  at $N=12$. The odd series is too short to show a trend, and the largest solved size in
  Table~\ref{tab:sweep} comes from even $N$.
  At these sizes polynomial and quasi-polynomial growth cannot be told apart, and the
  algorithm is unsound in any case. On tc+ the succinct-tree variants stop at $N=4$ in the sweep ($n=104$; about
  $5.1\times10^7$ queries for each standalone skip variant and $1.9\times10^8$ for the
  race), where
  \BCJLM{}+warm reaches $n=3024$. A separate run of the position-keyed variant solved
  $N=5$ ($n=180$) with about $1.4\times10^9$ queries.
\item \emph{Limits.} Of the $80$ (family, solver) pairs, $32$ solved the largest size
  on their list. At the next size above the largest one solved, $27$ pairs hit the
  memory cap and $21$ the time cap. Memory binds mainly for sequence keys,
  whose tables grow fastest. Fourteen frontiers of the succinct-tree solvers were still
  moving when the experiment stopped, so their entries are lower bounds.
\end{itemize}

\paragraph{RQ3: sharing.}
\begin{itemize}
\item \emph{Sequence keys.} On six families the footprint grew by an approximately
  constant factor per unit of $N$ over five or six consecutive sizes. The factor was
  about $2$ on counter\_core ($N=9..14$), counter\_ortl, counter\_rob and mcladder,
  $2.16$ on counter\_symsi and $3$ on jurdzinski. These short ranges cannot
  distinguish exponential from quasi-polynomial growth.
\item \emph{Position keys on black-box instances.} On $4{,}000$ small random duals ($n\le8$,
  $h\le4$), $205$ answers are wrong. In a separate sample of $1{,}500$ duals, $86$ answers are
  wrong. In $65$ of them the wrong value arises as described in Section~\ref{sec:sharing}, at
  the outermost level. In the other $21$, a wrong value arises deeper and propagates to the
  top. In a third sample of $1{,}200$ duals, entering the fallback before the outer value has
  reached its fixpoint coincided exactly with an unsafe start at the outermost level ($55$
  runs had both, $1{,}145$ neither), as the analysis predicts.
\item \emph{Position keys on parity games.} All $121{,}500{,}000$ games with exactly four
  vertices, and all $71{,}344$ with exactly three, are evaluated correctly, as are about $470{,}000$ games of up to $14$
  vertices produced by hill climbing towards the failure. The searched games do contain
  unsafe starts and wrong intermediate values, but these are always corrected before
  they reach the outermost level. Encoding failing black-box instances as games
  (Section~\ref{sec:sharing}) gives correct answers on all $14$ encodings, and so does the
  black-box instance padded to the game's size. Running the black-box instance along the
  game's wider tree alone still failed in $2$ of the $14$ trials with the implemented
  marking of universal children ($3$ of $14$ with an exact structural universality test),
  so these trials do not isolate width as the cause. The constructed 15-vertex game of
  Section~\ref{sec:sharing}, and the analogous games with $23$ to $31$ vertices, are
  evaluated wrongly. All 660 answers of the race solver in Table~\ref{tab:sweep} are correct,
  but the race inherits the unsoundness: it returns the wrong answer on the 15-vertex game.
\end{itemize}

%% file: sections/related.tex
\section{Related work}\label{sec:related}

\paragraph{Fixpoint evaluation and model checking.}
The modal $\mu$-calculus was introduced by Kozen~\cite{Kozen83}, and its model-checking
problem is polynomially equivalent to solving parity games~\cite{EJ91,Jurdzinski98}. Naive
evaluation of a formula with $d$ nested fixpoints (as in Section~\ref{sec:prelims}) costs
about $n^d$ applications of the one-step function. Emerson and Lei~\cite{EL86} observed that,
by monotonicity, an inner fixpoint of the same kind as its enclosing one need not be
restarted; this reduces the exponent from the number of fixpoints to the alternation depth,
which is $d$ itself when $\mu$ and $\nu$ alternate, as in ANP's hard formulas and the
game formulas of this paper (Theorems~\ref{thm:poly} and~\ref{thm:games} allow any
binders). Long, Browne,
Clarke, Jha and
Marrero~\cite{LBCJM94,BCJLM97} went further: by tabling the inner fixpoints of opposite kind
as well, indexed by the iteration counts of the enclosing loops, they obtained about
$n^{d/2}$ applications. The tabled algorithm we analyse is a variant of
theirs (Section~\ref{sec:tabled}). Our contribution
concerns the combination of its tables with ANP's warm start. On the broom tested in
Section~\ref{sec:experiments}, the combination used fewer queries than either part alone.

\paragraph{Parity games and quasi-polynomial algorithms.}
Parity games are positionally determined and in NP $\cap$ coNP~\cite{EJ91}, and in UP $\cap$
coUP~\cite{Jurdzinski98}. Zielonka's recursive algorithm~\cite{Zielonka98} is exponential in
the worst case but is among the fastest in practice. Calude et al.~\cite{CJKLS22} gave the
first quasi-polynomial algorithm, and several others followed: succinct progress
measures~\cite{JL17}, register games~\cite{Lehtinen18}, and a quasi-polynomial version of
Zielonka's algorithm~\cite{Parys19}. Czerwi\'nski et al.~\cite{CDFJLP19} showed that
every safety automaton that is a strong separator contains a universal tree, giving
a quasi-polynomial lower bound on its size in the worst case. Jurdzi\'nski, Morvan and
Thejaswini~\cite{JMT22} gave a universal attractor-decomposition algorithm, parameterised by a
pair of universal trees, of which Zielonka's, Parys's and Lehtinen et al.'s algorithms are
instances. Adaptive rules for pruning the trees have also been considered in this line of
work~\cite{JMT22}; the algorithms remain driven by universal trees.

\paragraph{The black-box model.}
Parys~\cite{Parys13} studied nested fixpoints of a monotone function given as a black box. He
showed that the problem is polynomial when the lattice is fixed, and stated that any
algorithm needs $\Omega(n^2/\lg n)$ queries already for one alternation. Arnold, Niwi\'nski and
Parys~\cite{ANP21} transferred the universal-tree method to this model, with a polynomial
query bound for $d=O(\lg n)$ and $n^{\lg(d/\lg n)+O(1)}$ queries for $d>\lg n$.
They proved that their prescribed schemes require universal trees
(Theorem~\ref{thm:anp}). Hausmann and Schr\"oder~\cite{HS21}
obtained quasi-polynomial nested fixpoint computation over arbitrary finite lattices from
universal graphs, and Jurdzi\'nski, Morvan and Thejaswini~\cite{JMT22} from their universal
algorithm. ANP also discuss pruning their symmetric evaluation~\cite[Remark~3.3]{ANP21}.
We are not aware of previous work observing that adaptive tabled evaluation defeats
ANP's dual instances, or
reading the tabled algorithm as the complete-tree instance of the universal-tree scheme.
Nor are we aware of previous work giving polynomially many queries in this model.
Theorem~\ref{thm:poly} answers ANP's Problem~1.1 in the polynomial sense: polynomially
many queries suffice.

\paragraph{Symbolic algorithms.}
In the set-based symbolic model, an algorithm may store sets of vertices and apply set
operations and one-step predecessor operations, and its cost is the number of such
operations. Chatterjee, Dvo\v{r}\'ak, Henzinger and Svozil~\cite{CDHS18} gave the first
quasi-polynomial set-based symbolic algorithm for parity games, and noted that the earlier
symbolic algorithms needed $O(n^d)$ or $O(n^{d/3+1})$ operations. Jurdzi\'nski et
al.~\cite{JMT22} also show that their universal algorithms can be implemented symbolically.
The black-box model, in which queries are applications of the one-step function, is the
natural abstraction of this setting, and it is the one in which our results hold.

\paragraph{Practical solvers and hard families.}
Oink~\cite{vD18Oink} implements and compares the modern parity game solvers and generates
several of the families we use; tangle learning~\cite{vD18} is among the strongest of them in
practice. PGSolver~\cite{FL09} provides the generators of Friedmann's families, which defeat
Zielonka's algorithm and several strategy-improvement rules, and of the classical ladder and
progress-measure families. We use these families as the established adversarial benchmarks.

\paragraph{Numeric methods.}
Parity games reduce to mean-payoff games~\cite{Jurdzinski98}, and mean-payoff games to
discounted games~\cite{ZP96}, whose one-step operators are contractions in the max-norm.
Chen, Li and Yannakakis~\cite{CLY24} showed that an approximate fixed point of such a
contraction, given by an oracle, can be located with polynomially many queries. OpenAI's
preprint~\cite{OpenAI26LP} presents a strongly polynomial algorithm for linear
programming with a Lean proof, and polynomial-time algorithms for discounted,
mean-payoff and parity games via contractions (for parity games, through a priority
mean-payoff game; the standard chain of reductions above is an alternative route). Its contraction algorithm uses an oracle
that evaluates the map at dyadic points to a requested precision; Fearnley's
exposition~\cite{Fearnley26} states the reduction for maps given by circuits.
Fijalkow~\cite{Fijalkow26} separately reports a Lean proof that explicit parity games are in P,
using OpenAI's one-sided extremal-sign recovery theorem, and also proved a polynomial bound
for a game-specific oracle (Section~\ref{sec:discussion}). Their game results concern
games, given explicitly or through such an oracle, not arbitrary monotone set functions. Section~\ref{sec:poly} carries the
contraction approach over to the black-box model: $2n$ queries at level sets reveal the
direction of the contraction at a point, which is all that a halving search needs;
Fearnley's hidden-vector solver needs in addition an acceptance test
(Section~\ref{sec:polytime}).

\paragraph{Formalisation.}
Our development uses Lean~4~\cite{Lean4} and Mathlib~\cite{Mathlib20}, in particular Mathlib's
fixpoints on complete lattices, which give the exact semantics a generic definition.

%% file: sections/discussion.tex
\section{Discussion and open problems}\label{sec:discussion}

\paragraph{Polynomial time for explicit parity games.}
Fijalkow~\cite{Fijalkow26} reports a Lean proof, not yet refereed, that a Turing machine can decide the
winner from a given vertex of an explicit parity game in time polynomial in the input
length. Running it from each vertex gives the winning region in polynomial time.
By the standard reductions~\cite{EJ91,Jurdzinski98}, explicit modal $\mu$-calculus model checking
is therefore in P as well. The formalisation uses minimum parity and unary priorities.
We can reverse the priority order and compress the priorities to $O(n)$ while preserving
the parity of each priority.

Fijalkow uses the one-sided extremal-sign recovery theorem from OpenAI's Lean
development~\cite{OpenAI26LP}, bypassing the preprint's general games theorem.
The preprint also presents a strongly polynomial algorithm for linear programming
and a route to polynomial-time algorithms for discounted, mean-payoff and parity games.
\begin{itemize}
\item \emph{Linear programming is machine-checked, in a rational form.} The Lean statement
  fixes a program on a rational random-access machine with exact $+,-,\times,\div$ and
  comparisons, and bounds its number of steps polynomially in the dimensions and every
  intermediate bit length polynomially in the input. We built the proof, confirmed that it
  uses only Lean's standard axioms, and confirmed with the authors' own comparator tool that
  the proved theorem is their published rational linear-programming challenge. That
  challenge quantifies over rational inputs and certifies optimality by primal and dual
  feasibility with equal objectives; the preprint's Theorem~1 is stronger: it covers
  arbitrary real data and returns a strictly complementary primal--dual pair when the
  optimum is finite.
\item \emph{The preprint's route to games.} For parity games it works with a priority
  mean-payoff game built from the indicator of even priorities, and it also mentions the
  deterministic reduction to ordinary mean payoff~\cite{Jurdzinski98}; followed by the
  reduction from mean payoff to discounted games~\cite{ZP96}, that standard chain is an
  alternative derivation, and it is the one we checked. The argument uses two new results. The first locates the fixed point of a max-norm
  contraction in polynomial time; we checked that it follows correctly from the second.
  The second is a two-sided form of their "extremal prices" theorem. The original
  Lean release proved only a one-sided form, which suffices for linear programming. It
  states a related contraction problem, for monotone maps only (it carries an explicit
  monotonicity hypothesis), without proving it; the preprint's contraction theorem covers
  general max-norm contractions.
\end{itemize}
Fearnley~\cite{Fearnley26} has since written an exposition of the contraction algorithm and
of how it settles the complexity of the game problems, parity games included. Its main text is
human-written; by its own AI-usage statement, the proofs of four technical lemmas in its
appendices were written by an AI model. This exposition and Fijalkow's Lean proof
give separate arguments for explicit parity games. Besides the Turing-machine theorem,
Fijalkow also proves a polynomial bound for a game-specific oracle: given a vertex and
a rational price vector, it answers whether one Bellman update of the derived stopping
game strictly increases that vertex's value. The answers depend on the priorities as
well as the edges. Neither statement gives a solver for arbitrary
monotone one-step functions on sets.

\paragraph{What the explicit result does not settle.}
The preprint's algorithm is numeric. It maintains a real number per vertex, evaluates the one-step
operator at real-valued points, and solves linear programs, all on the explicitly given game
graph. (The contraction algorithm itself, like that of Chen, Li and
Yannakakis~\cite{CLY24}, needs only oracle access to a real-valued map, and finds an
approximate fixed point.) Symbolic model checkers never see that graph. Their state spaces are typically
exponential in the size of the system description, and they manipulate only sets of states,
through set operations and predecessor computations. So the explicit result alone does not
bound the number of queries in the black-box model.

\paragraph{A correction to the first version.}
The first version of this paper (arXiv:2612.42286v1) stated that such numeric algorithms
do not apply to the set-based model, and that the query question remained open. Both
statements were wrong. The numeric fixed point can be located with set queries: $2n$
queries at level sets of the current point reveal in which direction the contraction
moves it (Corollary~\ref{cor:signs}), and one full evaluation of the contraction costs at
most $nd+1$ queries (Section~\ref{sec:polytime}). This simulation is what Theorem~\ref{thm:poly} and
Corollary~\ref{cor:fearnley} rest on. A numeric relaxation comes with geometry, distances
and contraction factors, which makes progress measurable, and this is what the polynomial
query bounds of Chen, Li and Yannakakis~\cite{CLY24} exploit. The halving search of
Section~\ref{sec:poly-halving} uses the same geometry. Lattice iteration alone has no such
measure.

\paragraph{What our results say about symbolic algorithms.}
\begin{itemize}
\item In the query model, $O(n^2\log(nd+2))$ queries suffice for every expression
  (Theorem~\ref{thm:poly}, machine-checked), and $2n+2$ for parity games with known
  priority sets (Theorem~\ref{thm:games}). The algorithm of Theorem~\ref{thm:poly} does
  exponential work between queries. For Theorem~\ref{thm:games}, reconstructing $f$ from
  the replies is cheap, and computing the value afterwards is an explicit problem
  (Section~\ref{sec:poly}).
\item ANP's asymmetric worklist algorithm queries every leaf of its prescribed tree.
  For the dual expressions $\FTd$ with $n\ge2$ and $h\ge1$, \BCJLM{}+warm uses
  $O(nd^2)$ queries (Theorem~\ref{thm:main}, machine-checked).
\item On several counter families, query counts for \BCJLM{}+warm rose rapidly over
  the measured range. The footprint counts distinct contexts visited during a run.
  It gives no lower bound on the peak memory required by adaptive algorithms in general.
\item Position-keyed reuse of table entries across the skip rule's fallback can return a
  wrong winning region, even on parity games. The failure has a precise shape: a least-fixpoint value is
  re-supported across a greatest-fixpoint iteration that was cut short.
\end{itemize}

\paragraph{Open problems.}
\begin{enumerate}
\item \emph{Polynomial work, unconditionally.} Corollary~\ref{cor:fearnley} rests on a
  proof that is unrefereed and that we have not checked. An unconditional route, through
  the machine-checked extremal-sign recovery theorem of OpenAI's Lean
  development~\cite{OpenAI26LP} that Fijalkow's proof also uses, appears plausible; we
  leave it to future work. A separate question is whether polynomial work between
  queries is compatible with the query count of Theorem~\ref{thm:poly}.
\item \emph{Symbolic algorithms.} Allowing only Boolean operations on whole sets of
  states between queries (union, intersection, complement and equality tests) is not by
  itself a real restriction. Whole sets can encode bits, as the empty set and the set of
  all states, so such operations can simulate ordinary computation. If the controller's
  own memory is not charged, the question is also easy: a query algorithm can be run on
  the blocks of a partition of the states, refined whenever a reply splits a block (at
  most $n-1$ restarts), with the block numbers stored in $O(\log n)$ sets. A meaningful
  symbolic question must therefore charge the controller as well. One precise version:
  a uniform controller, the same for all $n$, whose ordinary storage (bits, stack and any
  retained history) is charged, may hold at most polynomially many sets in $d$ and
  $\log n$ at any time, and may inspect sets only by whole-set tests such as equality.
  Can such a controller compute the nested fixpoint with polynomially many queries and set
  operations in $n$ and $d$, using control storage polynomial in $d$ and $\log n$? Our
  algorithms do not qualify: they enumerate candidate points or compute with real numbers.
\item \emph{A family hard for both sources.} Is there a family of games on which every
  evaluator of the tabled family, whatever tree it follows, must either pay for width or
  remember super-polynomially many situations? We know of no candidate among the sixteen
  standard families (Table~\ref{tab:sweep}), but the measured ranges are short and are
  cut off at different sizes for different algorithms, so the data do not settle it.
\item \emph{Sound sharing.} Is there a sharing rule that is sound for $\mathrm{CPre}$, for
  example one that detects re-supported values, and keeps the footprint polynomial on the
  known families?
\item \emph{Lower bounds for restricted algorithms.} In the query model
  Theorem~\ref{thm:poly} rules out super-polynomial lower bounds; if the $\Omega(n^2/\lg n)$
  bound stated by Parys~\cite{Parys13} for alternating fixpoints holds, it is within
  logarithmic factors of optimal. Is there a
  super-polynomial lower bound for natural restricted classes, such as tabled evaluation
  with any keying, or the space-bounded symbolic controllers of problem~2? For tabled evaluation such a
  statement must distinguish queries made from queries answered by a table.
\item \emph{Exact constants.} On ANP's instances with $n\ge2$, \BCJLM{}+warm attains
  the bound $h(h+1)n-h^2$ exactly on brooms. Among all black-box algorithms this is not
  optimal when $h$ is large, since Theorem~\ref{thm:poly} needs only $O(n^2\log(nh+2))$
  queries. Is $\Theta(nh^2)$ optimal among tabled evaluators of the kind defined in
  Section~\ref{sec:tabled}? (For general algorithms the question is not meaningful: an
  algorithm told that its input is a dual expression knows the answer in advance.)
\end{enumerate}

%% file: sections/ack.tex
\section*{Acknowledgments}

We thank Guy Amir (The University of Texas at Austin) for two rounds of detailed comments on
drafts of this paper, which improved its presentation substantially.

%% file: sections/aiuse.tex
\section*{Use of generative AI}
The authors directed the use of two large language models, checked the results and
are responsible for them. The first four items describe the work of Anthropic's Claude on
the original development; the fifth describes the later review and the drawn-tree proof,
and the sixth the query bounds of Section~\ref{sec:poly}.
\begin{itemize}
\item \emph{Ideas and proofs:} it proposed and tested conjectures, found the original proof
  of Theorem~\ref{thm:main} together with the authors, and constructed the counterexamples
  of Section~\ref{sec:sharing}.
\item \emph{Formalisation:} it wrote the original Lean~4 development, which Lean checks
  independently of how it was produced.
\item \emph{Code and experiments:} it wrote the Python and C++ implementations and the
  experiment scripts, and ran the experiments.
\item \emph{Text:} it drafted large parts of the paper. All the writing was thoroughly
  checked by the authors.
\item \emph{Review and drawn-tree proof.} Claude Code (Anthropic's Claude Opus~5.5)
  coordinated this part of the work under the authors' direction. It planned the checks,
  assigned separate tasks to OpenAI's \texttt{gpt-6.3-astra} (via the Codex CLI), kept each
  task's inputs separate where independence mattered, ran cold reviews of every result,
  and integrated and drafted the resulting changes and review notes. \texttt{gpt-6.3-astra}
  found and wrote the proof of Section~\ref{sec:counting}. A separate run formalised it
  in Lean with the earlier source files withheld. It received the compiled project and
  the permitted lemma statements, with instructions not to print proofs.
  \texttt{gpt-6.3-astra} also wrote the current text of
  Section~\ref{sec:recursive}, condensed from a full proof it reconstructed from the
  earlier Lean proof, checked that the Lean statements match the paper, and wrote the
  blind reimplementation of Section~\ref{sec:lean}.
\item \emph{The query bounds.} Claude Code coordinated this part as well. A review by
  \texttt{gpt-6.3-astra} observed that, for parity games, a few queries determine the
  one-step function (Theorem~\ref{thm:games}). Claude Code then proposed the reduction
  behind Theorem~\ref{thm:poly}, at first through the result of Chen, Li and
  Yannakakis. While checking it with exact rational arithmetic, \texttt{gpt-6.3-astra}
  found the elementary halving argument of Section~\ref{sec:poly-halving}, which removes
  that dependence. A separate Claude agent reimplemented the algorithm and tested it
  exhaustively on small cases. A Claude agent wrote the proof note from which
  Section~\ref{sec:poly} is condensed. Three cold reviews of the note by
  \texttt{gpt-6.3-astra} found gaps that were then fixed, for example that the median
  point must lie in the unit cube; one of them pointed to Fearnley's theorem behind
  Corollary~\ref{cor:fearnley}. Claude agents wrote the Lean formalisation, and
  \texttt{gpt-6.3-astra} audited its statements (Section~\ref{sec:lean-poly}).
\end{itemize}
The machine-checked results do not depend on trusting either model.
Section~\ref{sec:lean} lists the definitions a reader must trust for
Theorems~\ref{thm:poly}, \ref{thm:games} and~\ref{thm:main}. Section~\ref{sec:lazy} describes the additional hypotheses
for the general evaluator. The code and data of the first version are in the public
artifact; the new formalisation accompanies this revision and will be released with it
(Section~\ref{sec:lean}).